\documentclass[letterpaper]{article}
\usepackage{aaai2027}
\usepackage[hyphens]{url}
\usepackage{graphicx}
\usepackage{natbib}
\usepackage{caption}
\copyrighttext{Accepted at the AAAI 2027 Workshop on Foretelling the Future of AI through Mathematical Foundations: From Learning Architectures to Trustworthy Agents (MATH4AI), Montr\'eal, Canada, February 22, 2027.}

\usepackage{booktabs}
\usepackage{amsmath,amssymb,amsfonts,amsthm}
\usepackage{multirow}
\usepackage{array}
\usepackage{xcolor}
\usepackage{tikz}
\usepackage{pgfplots}
\pgfplotsset{compat=1.17}
\usetikzlibrary{positioning,arrows.meta,calc,fit,decorations.pathreplacing}
\usepgfplotslibrary{groupplots,fillbetween}
\newtheorem{proposition}{Proposition}
\newtheorem{lemma}{Lemma}
\theoremstyle{remark}

\newcommand{\dho}{0.590}
\newcommand{\dseen}{0.232}
\newcommand{\sho}{0.099}
\newcommand{\sseen}{0.059}
\newcommand{\ourparams}{5.25M}
\newcommand{\paramratio}{4.0}\newcommand{\stepratio}{3.8}
\newcommand{\fdho}{0.680}\newcommand{\fdseen}{0.298}
\newcommand{\fsho}{0.136}\newcommand{\fsseen}{0.061}
\newcommand{\nwdho}{0.845}\newcommand{\nwdseen}{0.603}
\newcommand{\nwsho}{0.076}\newcommand{\nwsseen}{0.051}
\newcommand{\nwodho}{0.544}\newcommand{\nwodseen}{0.383}
\newcommand{\nwosho}{0.055}\newcommand{\nwosseen}{0.043}
\newcommand{\kmdho}{0.828}\newcommand{\kmdseen}{0.634}
\newcommand{\kmsho}{0.096}\newcommand{\kmsseen}{0.062}
\newcommand{\kmEdho}{1.779}\newcommand{\kmEdseen}{1.726}
\newcommand{\kmEsho}{0.116}\newcommand{\kmEsseen}{0.087}
\newcommand{\rhomed}{0.008}
\newcommand{\kapmed}{22}
\newcommand{\Nmed}{12{,}800}
\newcommand{\noisefrac}{34}
\newcommand{\Ocd}{0.525}\newcommand{\Ocds}{0.205}
\newcommand{\Ocs}{0.074}\newcommand{\Ocss}{0.045}
\newcommand{\Ond}{0.736}\newcommand{\Onds}{0.311}
\newcommand{\Ons}{0.282}\newcommand{\Onss}{0.194}
\newcommand{\Fcd}{0.576}\newcommand{\Fcds}{0.248}
\newcommand{\Fcs}{0.080}\newcommand{\Fcss}{0.042}
\newcommand{\Fnd}{0.812}\newcommand{\Fnds}{0.441}
\newcommand{\Fns}{0.399}\newcommand{\Fnss}{0.323}
\newcommand{\Bcd}{1.150}\newcommand{\Bcds}{1.131}
\newcommand{\Bcs}{0.081}\newcommand{\Bcss}{0.066}
\newcommand{\Bnd}{12.53}\newcommand{\Bnds}{10.14}
\newcommand{\Bns}{6.442}\newcommand{\Bnss}{5.339}
\newcommand{\Kcd}{0.674}\newcommand{\Kcds}{0.421}
\newcommand{\Kcs}{0.049}\newcommand{\Kcss}{0.036}
\newcommand{\Knd}{8.902}\newcommand{\Knds}{7.515}
\newcommand{\Kns}{6.356}\newcommand{\Knss}{5.277}
\newcommand{\Wcd}{0.668}\newcommand{\Wcds}{0.422}
\newcommand{\Wcs}{0.052}\newcommand{\Wcss}{0.037}
\newcommand{\Wnd}{1.315}\newcommand{\Wnds}{1.042}
\newcommand{\Wns}{1.410}\newcommand{\Wnss}{1.122}
\newcommand{\Rcd}{0.363}\newcommand{\Rcds}{0.306}
\newcommand{\Rcs}{0.038}\newcommand{\Rcss}{0.031}
\newcommand{\Rnd}{3.237}\newcommand{\Rnds}{3.053}
\newcommand{\Rns}{6.111}\newcommand{\Rnss}{5.153}
\newcommand{\nadho}{0.785}\newcommand{\nadseen}{0.538}\newcommand{\nasho}{0.078}\newcommand{\nasseen}{0.052}
\newcommand{\dhoD}{0.719}\newcommand{\dseenD}{0.274}\newcommand{\shoD}{0.154}\newcommand{\sseenD}{0.087}
\newcommand{\fdhoD}{0.871}\newcommand{\fdseenD}{0.358}\newcommand{\fshoD}{0.189}\newcommand{\fsseenD}{0.090}
\newcommand{\dhoT}{0.902}\newcommand{\dseenT}{0.356}\newcommand{\shoT}{0.220}\newcommand{\sseenT}{0.134}
\newcommand{\fdhoT}{0.985}\newcommand{\fdseenT}{0.421}\newcommand{\fshoT}{0.209}\newcommand{\fsseenT}{0.114}

\title{When Does Amortized Inference Beat Classical Estimation?\\
A Local-Information Account for Stochastic Differential Equations}
\author{
    Arnav Agarwal\textsuperscript{\rm 1,\rm 2},
    Manikandan Padmanaban\textsuperscript{\rm 1},
    Jagabondhu Hazra\textsuperscript{\rm 1}
}
\affiliations{
    \textsuperscript{\rm 1}IBM Research India\\
    \textsuperscript{\rm 2}Indian Institute of Technology Bombay\\
    arnavaggarwal86@gmail.com, manipadm@in.ibm.com, jahazra1@in.ibm.com
}

\begin{document}
\maketitle

\begin{abstract}
When should an amortized neural estimator of the drift $f$ and
diffusion $\sigma$ of a stochastic differential equation (SDE) beat the
classical Kramers--Moyal (KM) estimators it implicitly competes with? We
give a local-information answer. In a neighbourhood holding $n$ transitions,
the best unbiased squared relative error is $1/(\rho n)$ for $f$ but
$1/(2n)$ for $\sigma$, where $\rho=f^2\Delta t/\sigma^2$ is the per-step
drift signal-to-noise ratio (median ${\approx}\rhomed$ in our corpus), so
drift is two orders of magnitude more information-starved; an
observation-noise ratio $\kappa$ starves diffusion too. A shrinkage
argument predicts where a learned prior helps: on drift always, on diffusion
only under noise. A model aligned with this structure (a moment-field
encoder over pooled KM statistics with locality-biased polynomial experts)
confirms every prediction we could test: it beats every usable classical
estimator on drift (seen-family error $\nwdseen\to\dseen$, below even a
truth-tuned kernel), loses to kernel regression on clean diffusion, and on
noisy diffusion reaches $\Ons$, where corrected classical estimators stay
near ${\approx}1.4$ and the learned baseline FIM-SDE at $\Fns$. A
bias--variance bin law extends the account to $d{=}2,3$, where diffusion
becomes starved even without noise and the network beats classical
estimators on both fields, though FIM-SDE keeps a small diffusion edge at
$d{=}3$.
\end{abstract}

\section{Introduction}
\label{sec:intro}

Many scientific questions about a noisy time series are not
forecasting questions. Given a record of a gene's expression level
\citep{alon2006systemsbiology}, a circadian oscillator's phase
\citep{goldbeter1995circadian}, a species' abundance, or a palaeoclimate
proxy, an investigator usually wants the \emph{mechanism} that produced the
record: which states are stable, how deep the barriers between them are, and
how much variability is intrinsic randomness rather than instrument error
\citep{wang2011waddington,scheffer2001regimeshifts}. Those are questions about the equation that generated the data, not about the next value of the series. A standard way to make
this precise is to model the state $x_t\in\mathbb{R}^d$ as the solution of an It\^o
stochastic differential equation (SDE),
\begin{equation}
  \mathrm{d}x_t = f(x_t)\,\mathrm{d}t + \sigma(x_t)\,\mathrm{d}W_t ,
  \label{eq:sde}
\end{equation}
with \emph{drift} $f:\mathbb{R}^d\to\mathbb{R}^d$ the deterministic
tendency of the state, \emph{diffusion} $\sigma(x)$ the size of the random
kicks (throughout, $\sigma$ acts coordinatewise), and $W_t$ a
$d$-dimensional Wiener process. Stable states are zeros of $f$ with
restoring slope, barriers are encoded in how $f$ varies between them, and
$\sigma$ measures intrinsic variability, so estimating $f$ and $\sigma$ from
observed paths is a direct route from measurement to mechanism.

\paragraph{Classical estimators are local.} The Kramers--Moyal (KM)
expansion \citep{risken1989fokker,siegert1998analysis} expresses both fields
as \emph{local conditional moments} of the increment
$\Delta x = x_{t+\Delta t}-x_t$ over a short time step $\Delta t$:
\begin{equation}
  \begin{aligned}
  f(x) &= \lim_{\Delta t\to0}\frac{\mathbb{E}[\Delta x\mid x_t{=}x]}{\Delta t},\\
  \sigma^2(x) &= \lim_{\Delta t\to0}\frac{\mathbb{E}[\Delta x^2\mid x_t{=}x]}{\Delta t},
  \end{aligned}
  \label{eq:km}
\end{equation}
with $\Delta x^2$ read coordinatewise when $d>1$: the drift at $x$ is
the average velocity of paths passing through $x$, the squared diffusion the
average squared displacement per unit time. Classical estimators replace the
expectations in \eqref{eq:km} by averages over transitions starting near
$x$, in grid bins \citep{friedrich2011complexity,nabeel2025pydaddy} or under
a smooth kernel \citep{lamouroux2009kernel}. They assume nothing about the
functional form of $f$ or $\sigma$, but they must be refit per system and
per bandwidth, they are biased by observation noise which inflates the
second moment \citep{bottcher2006noise,lehle2011noise}, and they suffer the
curse of dimensionality: $b$ bins per axis means $b^d$ cells, so resolution
or data-per-cell must give way as $d$ grows.

\paragraph{Learned estimators and the missing comparison.}
Parametric and semi-parametric alternatives trade locality for
structure: sparse regression over a fixed function library
\citep{brunton2016sindy,boninsegna2018sparse}, Gaussian-process drift priors
\citep{ruttor2013gp}, and latent-SDE methods fit per dataset through a
solver \citep{li2020latentsde}. \emph{Amortized} inference
\citep{cranmer2020sbi} goes further: a network is trained once on a large
corpus of simulated systems with known $f$ and $\sigma$, and a new record is
answered by a single forward pass; FIM-SDE \citep{seifner2025fimsde} does
this for \eqref{eq:sde} with one transformer token per observed transition
\citep{berghaus2024fimmjp,seifner2025imputation}. Learned SDE estimators are
usually compared with one another, yet their natural competitor is the
classical KM estimator: same data, no training, what a practitioner would
otherwise run. Two questions are rarely asked: does the network improve on
the classical estimate of the same record, and \emph{where} should it be
expected to, and why? Without the second, a win or a loss against a baseline
cannot be attributed to the architecture, the corpus, or the problem
itself.

\paragraph{Our thesis.} A classical KM estimator at $x$ uses only the
transitions that start near $x$; a trained network can also borrow from the
rest of the record and from everything it saw in training. Borrowing is
worth its risk only when the local evidence is too weak to determine the
field on its own, being \emph{information-starved}. Whether a neighbourhood is starved is computable from three measurable quantities: $\rho$, an observation-noise ratio $\kappa$, and the transitions it holds at a given resolution and dimension $d$ (\S\ref{sec:theory}).

\begin{figure*}[t]
  \centering
  \resizebox{0.90\textwidth}{!}{%
  \begin{tikzpicture}[
      >=Latex,
      mainblock/.style={draw, rounded corners=3pt, thick, align=center, font=\normalsize},
      qnode/.style={draw, rounded corners=2pt, thick, minimum width=0.8cm,
                   minimum height=0.5cm, align=center, font=\normalsize},
      token/.style={circle, draw, thick, minimum size=0.6cm, inner sep=0pt, font=\normalsize},
      panelbox/.style={draw, gray!50, dashed, thick, rounded corners=5pt},
      paneltitle/.style={anchor=north west, font=\normalsize\bfseries, text=black}]
    \draw[panelbox] (-0.5,-3.1) rectangle (6.1,2.7);
    \node[paneltitle] at (-0.3,2.4) {Stage 1: Moment-field encoder};
    \draw[panelbox] (6.3,-3.1) rectangle (12.5,2.7);
    \node[paneltitle] at (6.5,2.4) {Stage 2: Locality-biased decoder};
    \draw[panelbox] (12.7,-3.1) rectangle (18.8,2.7);
    \node[paneltitle] at (12.9,2.4) {Stage 3: Local polynomial experts};
    \begin{scope}[shift={(0,-0.5)}]
      \draw[->, thick, gray!70!black] (0,0) -- (1.4,0) node[right, font=\small] {$t$};
      \draw[->, thick, gray!70!black] (0,0) -- (0,1.8) node[above, font=\small] {$x$};
      \draw[cyan!80!blue, thick, smooth] plot coordinates {(0,1) (0.4,1.6) (0.9,0.3) (1.4,0.7)};
      \draw[blue!60!black, thick, smooth] plot coordinates {(0,0.3) (0.4,0.6) (0.9,1.4) (1.4,1.1)};
      \foreach \y in {0.5,1.0,1.5} \draw[gray!30] (0,\y) -- (1.4,\y);
      \node[below=6mm of {(0.7,0)}, font=\small, align=center] {Observed paths\\(binned in $x$)};
    \end{scope}
    \draw[->, thick, gray!80!black] (1.6,0) -- (2.7,0) node[midway, above, font=\small, align=center] {pool\\per bin};
    \foreach \i/\y in {1/1.5,2/0.75,3/0,4/-0.75,5/-1.5}
      \node[token, fill=blue!10, draw=blue!50] (z\i) at (3.1,\y) {$z_\i$};
    \node[below=2mm of z5, font=\small, align=center] {bin tokens\\$(m_1,m_2,c_1,n,\bar x)$};
    \node[mainblock, fill=blue!5, draw=blue!40, minimum height=3.5cm, minimum width=2.0cm] (enc) at (4.9,0) {Transformer\\encoder};
    \foreach \i in {1,...,5} \draw[->, gray!50, thick] (z\i.east) -- (enc.west |- z\i);
    \draw[->, line width=2pt, gray!30] (enc.east) -- (9.9,0);
    \node[qnode, fill=red!15, draw=red!40, text=red!80!black] (q0) at (8.1,1.2) {$q_0$};
    \node[qnode, fill=orange!15, draw=orange!40, text=orange!90!black] (q1) at (8.1,0.4) {$q_1$};
    \node[qnode, fill=orange!15, draw=orange!40, text=orange!90!black] (q2) at (8.1,-0.2) {$q_2$};
    \node[font=\normalsize, text=orange!90!black] at (8.1,-0.7) {$\vdots$};
    \node[qnode, fill=orange!15, draw=orange!40, text=orange!90!black] (qK) at (8.1,-1.2) {$q_K$};
    \node[draw=green!60!black, fill=green!10, thick, rounded corners=3pt, font=\small,
          inner sep=3pt, text=green!50!black] (nw) at (8.1,-2.4) {kernel KM seed at $\mu_k$};
    \draw[green!60!black, dashed, thick] (nw.north) -- (8.1,-1.8) -- (7.0,-1.8) -- (7.0,0.4);
    \foreach \q/\y in {q1/0.4,q2/-0.2,qK/-1.2} \draw[->, green!60!black, dashed, thick] (7.0,\y) -- (\q.west);
    \node[mainblock, fill=red!5, draw=red!40, minimum height=3.5cm, minimum width=2.2cm] (dec) at (11.1,0)
      {Cross-attention\\biased toward\\anchor $\mu_k$};
    \draw[->, thick, red!70!black] (q0.east) -- (dec.west |- q0) node[midway, above, font=\small] {shared};
    \draw[->, thick, orange!80!black] (q1.east) -- (9.9,0.1);
    \draw[->, thick, orange!80!black] (q2.east) -- (9.9,-0.2);
    \draw[->, thick, orange!80!black] (qK.east) -- (9.9,-0.6);
    \node[mainblock, fill=purple!5, draw=purple!40, minimum height=2.8cm, minimum width=1.8cm] (mlp) at (13.7,0) {MLP\\heads};
    \draw[->, thick, gray!80!black] (dec.east) -- (mlp.west);
    \node[mainblock, fill=teal!5, draw=teal!40, minimum height=3.4cm, minimum width=2.2cm] (gauss) at (16.8,0) {};
    \node[font=\normalsize, align=center] at (16.8,0.7) {Gaussian\\gates};
    \draw[->, thick, gray!80!black] (mlp.east) -- (gauss.west)
      node[midway, above=1mm, font=\small] {$a_k,s_k$}
      node[midway, below=1mm, font=\small, align=center] {$\mu_k,h_k$\\$\pi_k$};
    \begin{scope}[shift={(16.8,-0.8)}]
      \draw[->, gray!60] (-0.8,0) -- (0.8,0);
      \draw[thick, teal!80!black, smooth] plot coordinates {(-0.7,0) (-0.3,0.6) (0.1,0)};
      \draw[thick, purple!80!black, smooth] plot coordinates {(-0.2,0) (0.2,0.8) (0.6,0)};
      \draw[thick, orange!80!black, smooth] plot coordinates {(0.1,0) (0.5,0.4) (0.8,0)};
      \node[below=1mm of {(0,0)}, font=\footnotesize] {$w_k(x)$};
    \end{scope}
    \begin{scope}[shift={(19.2,-0.5)}]
      \draw[->, thick, gray!80!black] (0,0) -- (1.5,0) node[right, font=\small] {$x$};
      \draw[->, thick, gray!80!black] (0,0) -- (0,1.6) node[right, font=\small] {$\hat f,\hat\sigma$};
      \draw[black, thick, smooth] plot coordinates {(0,0.4) (0.5,1.2) (1.0,0.7) (1.4,0.2)};
      \node[below=5mm of {(0.75,0)}, font=\small, align=center] {one forward pass,\\no per-system fitting};
    \end{scope}
    \draw[->, thick, gray!80!black] (gauss.east) -- (19.1,0);
  \end{tikzpicture}}
  \caption{Architecture, defined once for general state dimension $d$.
  \textbf{Stage 1}: observed transitions are grouped by the state they start
  from (not by time) and pooled into at most $B$ bin tokens of Kramers--Moyal
  statistics \eqref{eq:binstats}; a transformer encodes them.
  \textbf{Stage 2}: one shared query $q_0$ and $K$ local queries $q_k$, each
  tied to an anchor location $\mu_k$, read the encoded bins. Each local query
  is first seeded with the classical kernel estimate at its anchor (green)
  and its attention is biased toward bins near that anchor.
  \textbf{Stage 3}: the queries emit the coefficients of local polynomial
  experts, which Gaussian gates $w_k(x)$ blend into $\hat f$ and $\hat\sigma$
  \eqref{eq:recombine}. Details in \S\ref{sec:model}.}
  \label{fig:overview}
\end{figure*}
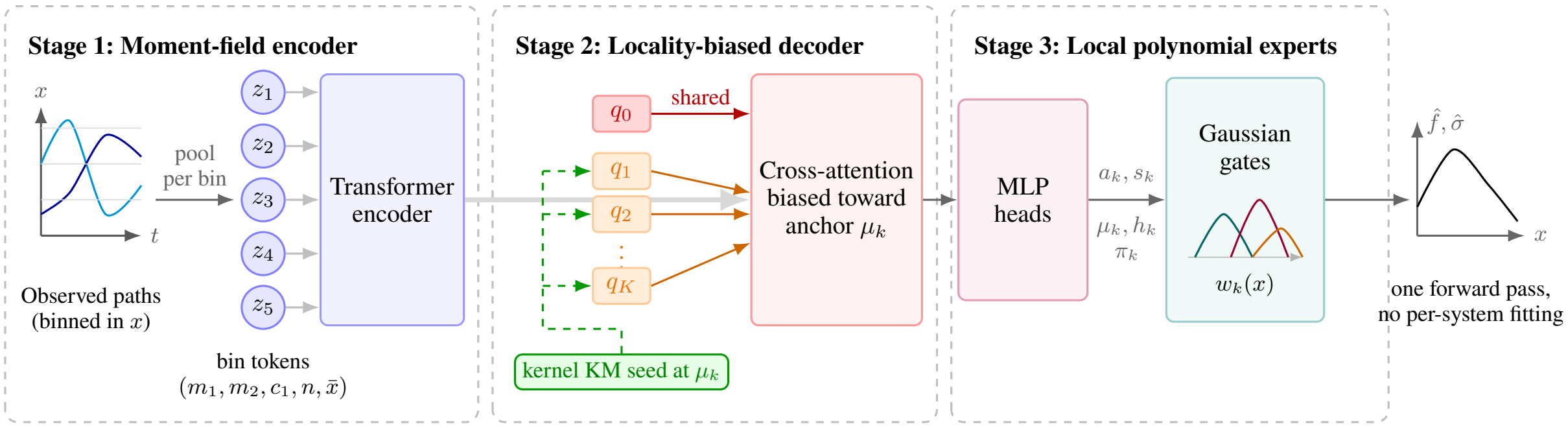

\paragraph{A model built so the comparison is direct.} To make ``does
the network improve on the classical estimate'' meaningful, we use a model
whose input \emph{is} the classical estimate: a \emph{moment-field encoder}
consuming exactly the pooled KM statistics of \eqref{eq:km} on a grid of
bins, and a decoder of \emph{local polynomial experts} whose queries are
seeded with a classical kernel estimate at their own location
(Figure~\ref{fig:overview}). Whatever it achieves beyond the classical
estimator, it achieves by learning to correct that very estimate.

\paragraph{Contributions.}
\begin{enumerate}
\item \textbf{A local-information account of amortized SDE inference}
  (\S\ref{sec:theory}): four propositions and a lemma, assembling classical
  information bounds into five testable predictions, all in quantities
  measurable on a corpus.
\item \textbf{An architecture aligned with that local structure}
  (\S\ref{sec:model}): a moment-field encoder and local polynomial experts
  with locality-biased decoding, defined once for general $d$, plus a fix to
  a structural floor in the diffusion output.
\item \textbf{A test of all five predictions}
  (\S\ref{sec:results}--\S\ref{sec:multid}) against binned, kernel,
  noise-aware and truth-tuned (oracle) classical estimators and FIM-SDE at a
  matched budget, split by observation noise, at $d{=}1,2,3$: every
  prediction we could test holds, and we report in full where results go against us,
  including a $d{=}3$ diffusion reversal against FIM-SDE that the bin law
  helps explain.
\end{enumerate}

\section{Problem Setting}
\label{sec:setting}

\paragraph{Task.} We observe $P$ paths from one unknown system
\eqref{eq:sde}, each sampled at up to $T$ time points with spacing
$\Delta t$, possibly corrupted by additive Gaussian measurement noise of
standard deviation $\eta$ ($y_t=x_t+\varepsilon_t$) and by random thinning
that drops observations independently. A \emph{transition} is a pair of
consecutive retained observations; $N$ counts them per record. The task,
identical at $d{=}1,2,3$, is to predict $f(x)$ and $\sigma(x)$ at arbitrary
query locations in a single forward pass, with no optimization on the new
system.

\paragraph{Notation.} Table~\ref{tab:notation} (Appendix~\ref{app:notation}) lists all symbols. Two carry the argument: the \emph{drift signal-to-noise ratio} $\rho=f^2\Delta t/\sigma^2$, the squared drift displacement in one step over the variance of the random kick, and the \emph{noise ratio} $\kappa=\eta^2/(\sigma^2\Delta t)$, the measurement-noise variance over the same kick variance.

\paragraph{The local statistics.} All estimators in this paper, classical
and learned, start from the same three pooled statistics of the transitions
that fall into a neighbourhood $\mathcal{N}$ of state space:
\begin{equation}
  \begin{gathered}
  m_1=\frac{\sum_{i\in\mathcal N}\Delta x_i}{\sum_{i\in\mathcal N}\Delta t_i},\qquad
  m_2=\frac{\sum_{i\in\mathcal N}\Delta x_i^2}{\sum_{i\in\mathcal N}\Delta t_i},\\
  c_1=\frac{\sum_{i\in\mathcal N}\Delta x_i\,\Delta x_i^{+}}{\sum_{i\in\mathcal N}\Delta t_i}.
  \end{gathered}
  \label{eq:binstats}
\end{equation}
Here $\Delta x_i^{+}$ is the next increment along the same path;
$m_1\approx f$ and $m_2\approx\sigma^2$ are the sample versions of the two moments in  \eqref{eq:km}, and the lag-1 moment $c_1$ is the covariance of consecutive
increments (Proposition~\ref{prop:lag}). Pooling (a ratio of sums) rather
than averaging per-increment ratios keeps the estimate finite when thinning
makes some steps short.

\paragraph{Classical baselines.} Four classical estimators run on exactly the same validation systems as the networks (details in Appendix~\ref{app:baselines}): \emph{binned KM}, the statistics \eqref{eq:binstats} on a uniform grid of $B$ bins, linearly interpolated (reported at the encoder's $B{=}128$ and at the best $B$ per column); \emph{kernel KM}, the Nadaraya--Watson estimator \citep{nadaraya1964,watson1964} with a rule-of-thumb bandwidth \citep{silverman1986density}; \emph{noise-aware kernel KM}, which applies the textbook corrections ($m_2{+}2c_1$ for $\sigma^2$, Proposition~\ref{prop:lag}; an instrumental-variable regression for $f$) when a lag-1 test detects noise; and \emph{oracle-bandwidth kernel KM}, which picks the best of $12$ bandwidths per system \emph{using the ground truth}, a bound rather than a method.

\paragraph{Learned baseline.} FIM-SDE \citep{seifner2025fimsde} is
trained \emph{from scratch} on our corpus and split, at the same $63$K
optimizer steps, and scored by the same evaluation code; comparing against a
checkpoint pretrained elsewhere would confound architecture with training
data.

\paragraph{Corpus.} At $d{=}1$ we train on $400$K simulated systems:
$30\%$ from a smooth family (polynomial drift of degree $\le3$, $\sigma^2$ a
non-negative polynomial of degree $\le2$) and $70\%$ from ten heterogeneous
mechanism classes chosen to vary qualitatively across state space
(Appendix~\ref{app:corpus}). Records use one of six sampling regimes
($\Delta t\in[0.001,0.008]$, $P\in[12,100]$ paths, $5{,}100$--$15{,}400$
transitions, median $\Nmed$). One third of systems receive additive
measurement noise and, independently, one third random thinning. Three
classes (\texttt{triple\_well}, \texttt{hill\_mm}, \texttt{periodic}) are
withheld from training entirely: \emph{held-out} numbers are zero-shot on
these classes, \emph{seen} numbers are new instances of the seven trained
classes; the validation set has $10{,}000$ systems. At $d{=}2,3$ the same heterogeneous
 palette is reused with each coordinate drawing its mechanism independently
(training: $250$K/$200$K systems; held-out evaluation: $5{,}000$ systems
drawn from the withheld classes only), so these corpora test how estimation
scales with dimension; held-out systems are separable across coordinates, while the smooth family's polynomials couple them.

\paragraph{Metric.} For each system and field $g\in\{f,\sigma\}$ we
compute the relative RMSE over a grid of query points,
$\lVert\hat g-g\rVert/\lVert g\rVert$, and report the median over systems;
$1.0$ is what predicting $\hat g\equiv0$ achieves. At $d{=}1$, held-out
(seen) numbers average the three (seven) family medians, and diffusion is
scored on the central $5$--$95\%$ of observed states because the smooth
family's $\sigma$ can pass through exact zeros; at $d{=}2,3$ medians are
pooled over systems and diffusion is scored on the full grid.

\paragraph{Clean and noisy systems.} Because the theory predicts that
observation noise changes which estimator wins on diffusion, every $d{=}1$
result is split by noise. Regenerating the validation set from the seeded
generator recovers true noise labels for $9{,}877$ of $10{,}000$ systems;
the rest take the data-only lag-1 label ($95\%$ agreement where both exist).
In total, $\noisefrac\%$ of validation systems are noisy.

\section{What a Neighbourhood Can Know}
\label{sec:theory}

This section asks how much one region of state space can say about $f$
and $\sigma$, and therefore when a learned estimator, which can also draw on
the rest of the record and its training corpus, has room to do better. One
idealization is used throughout: a \emph{neighbourhood} is a set of $n$
transitions starting at states close enough that $f$ and $\sigma$ are
effectively constant across them (one bin of the encoder's grid, or a
kernel's effective window). All proofs are in Appendix~\ref{app:proofs}.

\subsection{How much information one neighbourhood holds}

Inside a neighbourhood, the Euler discretization of \eqref{eq:sde}
makes each increment a constant drift step plus a Gaussian kick:
\begin{equation}
  \Delta x_i = f\,\Delta t + \sigma\sqrt{\Delta t}\;\xi_i,
  \qquad \xi_i\stackrel{\text{i.i.d.}}{\sim}\mathcal N(0,1),
  \label{eq:local}
\end{equation}
for $i=1,\dots,n$. The Cram\'er--Rao bound \citep{kay1993estimation}
says how well any unbiased estimator can recover $f$ and $\sigma$ from these
$n$ numbers.

\begin{proposition}[Local information]\label{prop:info}
Under \eqref{eq:local}, with $\rho=f^2\Delta t/\sigma^2$:
\begin{enumerate}
\item[(a)] every unbiased estimator $\hat f$ of the drift satisfies
  \begin{equation}
    \frac{\mathbb E(\hat f-f)^2}{f^2}\;\ge\;\frac{1}{\rho\,n},
    \label{eq:crf}
  \end{equation}
  and the pooled moment $m_1$ attains this bound;
\item[(b)] every unbiased estimator of $\sigma^2$ has relative variance at
  least $2/n$; $m_2$ attains it up to a term of order $\rho$, and
  $\hat\sigma=\sqrt{m_2}$ has relative variance
  \begin{equation}
    \frac{\mathrm{Var}(\hat\sigma)}{\sigma^2}\;\approx\;\frac{1}{2n};
    \label{eq:crs}
  \end{equation}
\item[(c)] the ratio of the two relative errors is therefore $2/\rho$.
\end{enumerate}
\end{proposition}

\paragraph{What this says.} Every increment measures the diffusion
directly, because the diffusion \emph{is} the random part of the increment;
the drift is a small systematic shift $f\Delta t$ hidden under a kick of
size $\sigma\sqrt{\Delta t}$, and $\rho$ is the squared ratio of the two.
When $\rho$ is small, a neighbourhood needs $2/\rho$ times more transitions
to determine $f$ as well as $\sigma$---a property of the data, not of any
estimator \citep{florenszmirou1993}.

\paragraph{How starved is a real corpus?} Over $12$ validation shards
the median of $\rho$ is $\rhomed$ (per-family medians $0.0002$--$0.056$), so
drift needs about $250$ times more transitions than diffusion. A typical
record has $N\approx\Nmed$, so a grid of $B{=}128$ bins holds $n\approx100$
per bin, and by Proposition~\ref{prop:info} the per-bin relative standard
error is about $1.1$ for $f$ and $0.07$ for $\sigma$. A purely local drift estimate
at this resolution is worse than predicting zero, while a purely local
diffusion estimate is already good. Figure~\ref{fig:bins} (Appendix~\ref{app:figs}) shows this on a real validation system.

\subsection{What a learned prior can add}

A trained network can combine the local estimate with a prediction
formed from everything else it knows---the other neighbourhoods of the
record and the systems in its corpus. The simplest model of that combination
is shrinkage \citep{efron1973stein}.

\begin{proposition}[What a learned prior can buy]\label{prop:shrink}
Let $\hat\theta\sim\mathcal N(\theta,v)$ be a local estimate with variance
$v$, let $m$ be a prediction of $\theta$ formed from other information, and
consider the combination
\begin{equation}
  \tilde\theta = w\,\hat\theta + (1-w)\,m,\qquad 0\le w\le1 .
  \label{eq:shrink}
\end{equation}
\begin{enumerate}
\item[(a)] If $\theta\sim\mathcal N(m,\tau^2)$, i.e.\ the prior is correct
  and has spread $\tau^2$, the risk-optimal weight and the resulting risk
  are
  \begin{equation}
    w^*=\frac{\tau^2}{\tau^2+v},\qquad
    \mathbb E(\tilde\theta-\theta)^2=\frac{v}{1+v/\tau^2}<v .
    \label{eq:shrinkrisk}
  \end{equation}
\item[(b)] If instead the true value is offset from the prior's centre by a
  fixed amount, $\theta=m+b$ (a system unlike anything in the corpus), the
  same weight $w^*$ has risk
  \begin{equation}
    \mathbb E(\tilde\theta-\theta)^2 = w^{*2}v + (1-w^*)^2\,b^2 .
    \label{eq:misspec}
  \end{equation}
\end{enumerate}
\end{proposition}

\paragraph{Why this describes a network.} A network trained with
squared loss on a corpus learns, in the limit, the posterior mean of the
target given its input under that corpus; the conjugate rule
\eqref{eq:shrink} is its simplest instance, and pooling over neighbouring
bins is the same operation with $m$ formed from the neighbours. (Training
uses per-system \emph{relative} MSE, a weighted squared loss with a
correspondingly weighted posterior-mean limit; shrinkage is an explanatory
model, not a bound on the trained network.) Two facts follow
(Figure~\ref{fig:shrink},
Appendix~\ref{app:figs}): the gain from a correct prior is negligible when
$v/\tau^2$ is small and large when it is big, and a wrong prior
\eqref{eq:misspec} costs most at intermediate $v/\tau^2$, where the network
leans on the prior although the local evidence would have been reasonable
on its own.

\paragraph{Three predictions for $d{=}1$.} Combining
Propositions~\ref{prop:info} and~\ref{prop:shrink}, with prior spreads of
comparable relative size for the two fields, gives three predictions that
\S\ref{sec:results} tests.
\begin{itemize}
\item[\textbf{P1}] \emph{Drift gains are large everywhere.} The gain
  grows with $v/\tau^2$, and $v$ is about $250\times$ larger for drift: the
  network should beat classical estimators on drift by a wide margin, on
  seen and held-out families alike.
\item[\textbf{P2}] \emph{The prior's reach shows on drift.} A
  misspecified prior costs $(1-w^*)^2b^2$, largest where $v$ is large: the
  seen/held-out gap should be wider for drift, and on unseen families a
  well-tuned local estimator may close in on the network for drift.
\item[\textbf{P3}] \emph{Clean diffusion is a hard baseline.} Where
  $v$ is small the best possible gain is small and a misspecified prior can
  hurt; under noise, where Proposition~\ref{prop:lag} makes $v$ large, the
  network should win.
\end{itemize}

\subsection{Observation noise and the lag-1 moment}

Measurement noise is the second way a neighbourhood becomes starved.
Observing $y_t=x_t+\varepsilon_t$ puts the difference of two independent
noise draws into each increment, inflating the second moment and making
consecutive increments negatively correlated---well known for realized
volatility in finance \citep{zhang2005twoscales} and KM estimation in
physics \citep{bottcher2006noise,lehle2011noise}. The lag-1 moment $c_1$
measures this correlation.

\begin{proposition}[What the lag-1 moment carries]\label{prop:lag}
Observe $y_t=x_t+\varepsilon_t$ with $\varepsilon_t$ i.i.d.\ $\mathcal
N(0,\eta^2)$, and compute $m_2$ and $c_1$ \eqref{eq:binstats} from the
observed increments, treating the neighbourhood's transition set as
fixed (noise also perturbs bin assignment, not modelled here). For locally linear $f$ (slope
$f'$) and constant $\sigma$, to leading order in $\Delta t$,
\begin{align}
  \mathbb E\,m_2 &= \sigma^2 + \frac{2\eta^2}{\Delta t} + f^2\Delta t,
  \label{eq:m2noise}\\
  \mathbb E\,c_1 &= -\frac{\eta^2}{\Delta t} + (f'\sigma^2+f^2)\,\Delta t .
  \label{eq:c1noise}
\end{align}
Hence $m_2+2c_1$ removes the noise inflation. With $f=0$, its relative
variance is
\begin{equation}
  \frac{\mathrm{Var}(m_2+2c_1)}{\sigma^4}
  =\frac{6+8\kappa+8\kappa^2}{n}+O(n^{-2}),
  \label{eq:kappa}
\end{equation}
where $\kappa=\eta^2/(\sigma^2\Delta t)$ is the noise ratio.
\end{proposition}

\paragraph{What this says.} Proposition~\ref{prop:lag} has three
consequences that matter for everything that follows.
\begin{enumerate}
\item \emph{On clean data the correction hurts.} With $\kappa=0$,
  \eqref{eq:kappa} gives $6/n$, three times the $2/n$ of $m_2$ alone, so
  applying it unconditionally loses accuracy on every clean record.
\item \emph{Under noise, the corrected moment pays \eqref{eq:kappa}.}
  For large $\kappa$ this corrected estimate of $\sigma$ has relative
  standard error $\approx\sqrt2\,\kappa/\sqrt n$, so once
  $\kappa\sim\sqrt n$, diffusion is as starved as drift for this estimator
  (we expect, but do not prove, a comparable price for any local
  correction). Among noisy corpus systems the median $\kappa$ is $\kapmed$
  (IQR $4.6$--$78$) and $65\%$ have $\kappa>10=\sqrt{100}$; at the median
  $\kappa$, a $100$-transition bin has corrected relative error $\approx3$
  (Figure~\ref{fig:bins}d) and even pooling a whole record leaves
  $\approx0.28$. On noisy records a learned prior should therefore help
  diffusion too.
\item \emph{$c_1$ also carries a second signal.} The
  $f'\sigma^2\Delta t$ term in \eqref{eq:c1noise} is the local
  mean-reversion slope; it grows with $\Delta t$ while the noise term
  shrinks. A network seeing $(m_1,m_2,c_1)$ can decide per bin which it is
  reading; \S\ref{sec:results} shows which one ours uses.
\end{enumerate}

\subsection{Resolution, bins and dimension}

A neighbourhood must be small enough that $f$ and $\sigma$ are nearly
constant across it, yet large enough to hold many transitions; on a grid
this trade-off is set by the bin count, and it changes with dimension.

\begin{proposition}[Bin resolution in $d$ dimensions]\label{prop:binlaw}
Let a product grid of $B$ bins over a region in $\mathbb R^d$ have side
$h\propto B^{-1/d}$ and share $N$ transitions evenly. Let
$g\in\{f,\sigma\}$ be twice differentiable, register each bin's estimate
at the bin's mean state, and reconstruct $g$ by interpolating linearly
between the registered points (as the binned-KM baseline does). Then the
squared relative error of this estimator is
\begin{equation}
  R_g(B)\;\approx\;\underbrace{c_g\,B^{-4/d}}_{\text{resolution (bias)}}
  +\underbrace{V_g\,B/N}_{\text{variance}},
  \qquad V_f=\frac1\rho,\;\;V_\sigma=\frac12,
  \label{eq:binlaw}
\end{equation}
where $c_g$ measures the curvature of $g$. The error is minimized at
\begin{equation}
  B_g^*=\Big(\frac{4c_gN}{dV_g}\Big)^{d/(d+4)},\qquad
  R_g^*\propto N^{-4/(d+4)} .
  \label{eq:bstar}
\end{equation}
\end{proposition}

\begin{lemma}[Refinement loses nothing]\label{lem:refine}
The statistics in \eqref{eq:binstats} are ratios of sums over transitions
(counts, $\sum x$, $\sum\Delta t$, $\sum\Delta x$, $\sum\Delta x^2$,
$\sum\Delta x\,\Delta x^{+}$). If a grid $G'$ refines a grid $G$, the
statistics on $G$ are a deterministic function of those on $G'$. By the
data-processing inequality \citep{cover2006elements}, no estimator that sees
only the $G$-statistics can do better than the best estimator that sees the
$G'$-statistics.
\end{lemma}

\paragraph{What this says.} Proposition~\ref{prop:binlaw} is the classical
bias--variance trade-off of nonparametric regression
\citep{tsybakov2009nonparametric}, specialized to the two KM fields, and it
has three consequences.
\begin{enumerate}
\item \emph{Diffusion wants a finer grid than drift.} Because
  $V_f/V_\sigma=2/\rho$ is large,
  $B^*_\sigma/B^*_f=\big((c_\sigma/c_f)(2/\rho)\big)^{d/(d+4)}>1$ unless
  diffusion is much smoother than drift: drift is variance-dominated and
  prefers coarse bins.
\item \emph{The best achievable local error grows with $d$.} $R^*_g$
  decays as $N^{-4/(d+4)}$ ($N^{-0.8}$ at $d{=}1$, $N^{-0.57}$ at $d{=}3$);
  equivalently a neighbourhood of fixed side holds $\propto Nh^d$
  transitions, so diffusion moves toward the starved regime as $d$ grows,
  even without noise.
\item \emph{A fixed bin budget loses resolution as $d$ grows, and
  nothing downstream can recover it.} At fixed $B{=}128$ the bins per axis
  are $128$, $11$ and $5$ at $d{=}1,2,3$, and the resolution term of
  \eqref{eq:binlaw} grows from $B^{-4}$ to $B^{-4/3}$. A network reading the
  binned statistics can undo \emph{variance} by pooling bins, but by
  Lemma~\ref{lem:refine} it cannot recover \emph{resolution} summed away
  before it saw the data.
\end{enumerate}
These give two further predictions, tested in \S\ref{sec:results} and
\S\ref{sec:multid}:
\begin{itemize}
\item[\textbf{P4}] \emph{Bin law.} For classical binned KM, drift is
  best on a coarse grid, diffusion on a finer one, growing finer (in total
  bins) with $d$.
\item[\textbf{P5}] \emph{Dimension starves diffusion.} At $d\ge2$ the
  network should beat classical estimators on diffusion even on clean data,
  while a fixed encoder budget caps its own diffusion accuracy at $d{=}3$.
\end{itemize}
Table~\ref{tab:predictions} (Appendix~\ref{app:notation}) collects the
five predictions at a glance.

\section{A Model Aligned with Local Structure}
\label{sec:model}

Every component mirrors \S\ref{sec:theory} and is written once for $x\in\mathbb R^d$, used unchanged at $d{=}1,2,3$ (Figure~\ref{fig:overview}).

\subsection{Moment-field encoder}

We divide the observed range of $x$ into a budget of $B$ bins (for $d>1$, a
product grid with $\mathrm{round}(B^{1/d})$ bins per axis, keeping only the
cells that contain data) and compute, in every bin, the pooled statistics
$m_1,m_2,c_1$ of \eqref{eq:binstats}. Each bin becomes one token carrying
these three moments together with the bin's transition count, mean time
step, mean state $\bar x$ (per axis) and an occupancy flag. A transformer
encoder \citep{vaswani2017attention} with a single block runs over the
tokens. Figure~\ref{fig:momentbins} (Appendix~\ref{app:figs})
contrasts this with a transition-level encoding. Three details follow
directly from \S\ref{sec:theory}:
\begin{itemize}
\item \emph{Pooled, not averaged.} $m_1=\sum\Delta x/\sum\Delta t$ is
  the efficient estimator of Proposition~\ref{prop:info}; a mean of ratios
  diverges when thinning makes a step short.
\item \emph{Registered at the mean state.} The pooled estimate targets
  $g$ at the bin's occupation-weighted mean state $\bar x$, cancelling the
  first-order bias inside the bin (Proposition~\ref{prop:binlaw}).
\item \emph{The lag-1 moment is included} as a raw input, not a fixed
  correction (harmful on clean data), so the network can sense noise and
  mean reversion (Proposition~\ref{prop:lag}).
\end{itemize}
It reads at most $B{=}128$ tokens per record, against up to $15{,}360$ for a transition-level encoder.

\subsection{Local polynomial experts}

The output must represent fields that behave differently in different
regions, which a single global polynomial cannot do without trading accuracy
between regions (Appendix~\ref{app:figs}, Figure~\ref{fig:whyalocal}). We
write each field as a shared global component plus $K$ smoothly blended
local components. Let $\phi(x)$ collect the monomials of $x$ up to a fixed
degree ($3$ for drift, $2$ for $\sigma^2$; $4$, $10$ or $20$ coefficients at
$d{=}1,2,3$). Expert $k$ has coefficients $a_k$, anchor
$\mu_k\in\mathbb R^d$, width $h_k$ and log-weight $\pi_k$; its gate and the
resulting drift are
\begin{gather}
  w_k(x)=\mathrm{softmax}_k\!\Big[\pi_k-\tfrac12\big\lVert(x-\mu_k)/h_k\big\rVert^2\Big],
  \label{eq:gates}\\
  \hat f(x)=\langle a_0,\phi(x)\rangle+\sum_{k=1}^{K} w_k(x)\,\langle a_k,\phi(x)\rangle .
  \label{eq:recombine}
\end{gather}
Every expert contributes at every point, weighted by closeness to its
anchor; there is no hard routing. This is a trainable partition-of-unity
local regression \citep{babuska1997pum,fan1996local}, not a sparse
mixture-of-experts \citep{jacobs1991moe,shazeer2017moe}
(Appendix~\ref{app:moe}). Anchors sit on a fixed grid with a small learned
offset, because freely learned anchors collapse during training.

Approximation is not the bottleneck: the least-squares fit of this
basis to the true held-out fields, already at $K{=}8$, reaches relative
error $0.0021$ ($f$) and $0.0006$ ($\sigma$), two orders of magnitude below
any trained model, so the remaining error of every
model is \emph{estimation} error, the regime \S\ref{sec:theory} describes.

\subsection{Decoder, diffusion head and training}

The expert parameters $(a_k,\mu_k,h_k,\pi_k)$ are produced by a
DETR-style set decoder \citep{carion2020detr} with a shared query $q_0$ and
one local query $q_k$ per expert. Each local query (not $q_0$) is
\emph{seeded} with the classical kernel KM estimate at its anchor $\mu_k$,
and its cross-attention to the bin tokens is biased toward bins near
$\mu_k$, with a bandwidth learned per head (Appendix~\ref{app:figs},
Figure~\ref{fig:localdecode}): in the language of
Proposition~\ref{prop:shrink}, the seed is the local estimate $\hat\theta$
and the decoder learns how far to move it.

$\sigma^2$ must be positive. Enforcing positivity per component makes
the shared softplus term a pointwise floor that experts can raise but never
lower; we instead apply the nonlinearity once, to the blended sum,
\begin{equation}
  \hat\sigma^2(x)=\mathrm{softplus}\Big(s_0(x)+\sum_{k}w_k(x)\,s_k(x)\Big),
  \label{eq:sighead}
\end{equation}
where $s_0$ and $s_k$ are the shared and per-expert degree-2 polynomials for $\sigma^2$, built like $\langle a_k,\phi(x)\rangle$, so experts can also subtract; in a $d{=}1$ diagnostic this lowers the
observed diffusion floor from $0.18$ to $0.0006$. The network evaluates
\eqref{eq:recombine} and \eqref{eq:sighead} analytically at the query points
and is trained to minimize the per-system relative mean squared error of
both fields, matching the evaluation metric, with $K{=}32$ experts,
$B{=}128$ bins, one encoder and four decoder blocks (\ourparams{}
parameters), selected by ablation at $d{=}1$ (Appendix~\ref{app:ablate})
and reused unchanged, never re-tuned, at $d{=}2,3$.

\section{One Dimension: Testing P1--P4}
\label{sec:results}

\begin{table*}[t]
  \centering
  \small
  \setlength{\tabcolsep}{3.3pt}
  \begin{tabular}{l cc cc cc @{\hskip 10pt} cc cc cc}
    \toprule
    & \multicolumn{6}{c}{Drift} & \multicolumn{6}{c}{Diffusion} \\
    \cmidrule(lr){2-7}\cmidrule(lr){8-13}
    & \multicolumn{2}{c}{all} & \multicolumn{2}{c}{clean} & \multicolumn{2}{c}{noisy}
    & \multicolumn{2}{c}{all} & \multicolumn{2}{c}{clean} & \multicolumn{2}{c}{noisy} \\
    \cmidrule(lr){2-3}\cmidrule(lr){4-5}\cmidrule(lr){6-7}\cmidrule(lr){8-9}\cmidrule(lr){10-11}\cmidrule(lr){12-13}
    Method & h.-o. & seen & h.-o. & seen & h.-o. & seen & h.-o. & seen & h.-o. & seen & h.-o. & seen \\
    \midrule
    \multicolumn{13}{l}{\emph{Classical (no training)}} \\
    Binned KM, encoder grid ($B{=}128$) & \kmEdho & \kmEdseen & \Bcd & \Bcds & \Bnd & \Bnds & \kmEsho & \kmEsseen & \Bcs & \Bcss & \Bns & \Bnss \\
    Kernel KM, rule-of-thumb $h$ & \nwdho & \nwdseen & \Kcd & \Kcds & \Knd & \Knds & $\mathbf{\nwsho}$ & $\mathbf{\nwsseen}$ & $\mathbf{\Kcs}$ & $\mathbf{\Kcss}$ & \Kns & \Knss \\
    Kernel KM, noise-aware & \nadho & \nadseen & \Wcd & \Wcds & \Wnd & \Wnds & \nasho & \nasseen & \Wcs & \Wcss & \Wns & \Wnss \\
    \midrule
    \multicolumn{13}{l}{\emph{Learned (trained on the same corpus, matched budget)}} \\
    FIM-SDE & \fdho & \fdseen & \Fcd & \Fcds & \Fnd & \Fnds & \fsho & \fsseen & \Fcs & \Fcss & \Fns & \Fnss \\
    Ours & $\mathbf{\dho}$ & $\mathbf{\dseen}$ & $\mathbf{\Ocd}$ & $\mathbf{\Ocds}$ & $\mathbf{\Ond}$ & $\mathbf{\Onds}$ & \sho & \sseen & \Ocs & \Ocss & $\mathbf{\Ons}$ & $\mathbf{\Onss}$ \\
    \midrule
    \textcolor{gray}{Kernel KM, oracle $h$ (uses truth)} & \textcolor{gray}{\nwodho} & \textcolor{gray}{\nwodseen} & \textcolor{gray}{\Rcd} & \textcolor{gray}{\Rcds} & \textcolor{gray}{\Rnd} & \textcolor{gray}{\Rnds} & \textcolor{gray}{\nwosho} & \textcolor{gray}{\nwosseen} & \textcolor{gray}{\Rcs} & \textcolor{gray}{\Rcss} & \textcolor{gray}{\Rns} & \textcolor{gray}{\Rnss} \\
    \bottomrule
  \end{tabular}
  \caption{Median relative RMSE at $d{=}1$ on the same $10{,}000$
  validation systems (lower is better; $1.0$ = predicting zero). ``h.-o.''
  are the three withheld classes; ``seen'' are new instances of the seven
  trained classes; clean/noisy splits by observation noise ($\noisefrac\%$
  of systems). Ours: mean over three seeds in the ``all'' columns (s.d.\
  $\le0.008$ per cell) and the per-system seed mean in the split columns.
  Bold: best
  usable method per column; the grey row tunes its bandwidth on the ground
  truth, a bound, not a method. Binned KM at its best $B$ reaches
  $\kmdho/\kmdseen$ on drift and $\kmsho/\kmsseen$ on diffusion, behind kernel KM except on held-out drift.}
  \label{tab:main}
\end{table*}

Table~\ref{tab:main} is the central result; its clean/noisy columns are what the theory says to look at.

\paragraph{Against FIM-SDE.} Under the matched budget, our model has
$13\%$ lower held-out and $22\%$ lower seen drift error ($\dho$/$\dseen$ vs
$\fdho$/$\fdseen$) and $27\%$ lower held-out diffusion error ($\sho$ vs
$\fsho$; seen diffusion ties), with $\paramratio\times$ fewer parameters at
$\stepratio\times$ the training step rate.

\paragraph{P1: the drift gain is large, everywhere.} Our model reaches
$\dho$ held-out and $\dseen$ seen drift error, against $\nwdho$ and
$\nwdseen$ for kernel KM. On the encoder's own $128$-bin grid, binned KM
drift is $\kmEdho$, worse than predicting zero, as the per-bin standard
error of $1.1$ from Proposition~\ref{prop:info} anticipates; the network
starts from exactly those statistics and ends at $\dho$. On clean seen
systems it also beats the
oracle-bandwidth estimator ($\Ocds$ vs $\Rcds$), so the gain is not just
bandwidth selection, and it beats kernel KM on every one of the ten
mechanism classes. The size of the gain does not track a family's median
$\rho$, but it does track whether the family was seen in training, which is
P2.

\paragraph{P2: the prior's reach shows on drift.} Our held-out drift
error is $2.5\times$ our seen error, against $1.7\times$ for diffusion, and
on clean held-out drift the oracle-bandwidth estimator ($\Rcd$) beats the
network ($\Ocd$): the $(1-w^*)^2b^2$ term of
Proposition~\ref{prop:shrink}---where local evidence is weak the network
leans on its prior, and on these families the prior is wrong. Kernel KM pays
no such cost (ratios $1.4\times$/$1.5\times$); FIM-SDE's ratio is large but
equal across fields ($2.3\times$/$2.2\times$), so the drift-specific gap
holds for our model but not for every learned estimator.

\paragraph{P3: diffusion splits on noise.} On clean records, local
diffusion estimation is near its information limit
(Proposition~\ref{prop:info}) and kernel KM is the best usable method in the
table ($\Kcs$ vs our $\Ocs$ held-out, $\Kcss$ vs $\Ocss$ seen); the network
does not merely tie it, it loses, consistent with a misspecified prior at
small $v/\tau^2$ (Figure~\ref{fig:shrink}). On noisy records the picture
inverts: uncorrected kernel KM exceeds error $5$, the textbook corrections
bring it only to $1.1$--$1.4$, no better than predicting zero, as
\eqref{eq:kappa} predicts when $\kappa\gg\sqrt n$---while the network
reaches $\Ons$ held-out and $\Onss$ seen, the scale \eqref{eq:kappa} gives
for a \emph{single} estimate pooling an entire record
(Proposition~\ref{prop:shrink}). Noisy records are also where our diffusion
advantage over FIM-SDE comes from ($\Ons$ vs $\Fns$ held-out). The ``all''
column hides this: kernel KM has the lowest median there only because two
thirds of systems are clean.

\paragraph{P4 at $d{=}1$: the bin law in the classical sweep.}
Proposition~\ref{prop:binlaw} also predicts how binned KM itself
behaves (Figure~\ref{fig:binsweep}, Appendix~\ref{app:figs}). Each doubling
of $B$ from $64$ to $512$ multiplies drift error by $1.35$, $1.39$, $1.32$,
against the predicted $\sqrt2=1.41$, and the predicted level
$\sqrt{B/(\rho N)}$, with no fitted constants, is within a factor of $1.7$
of the measured curve for $B\ge64$. Diffusion has an interior optimum at
$B{=}64$ while drift is best at the coarsest grid tested, as
$B^*_\sigma>B^*_f$ requires. Our network, reading the $B{=}128$ statistics,
sits far below both curves on drift.

\paragraph{What the network does with $c_1$.} A control trained on
shuffled increment pairs, destroying the information in $c_1$, shows the
network reads $c_1$ mainly as a mean-reversion signal, not a noise signal:
the penalty from losing $c_1$ grows with \emph{coarser} sampling, where the
$f'\sigma^2\Delta t$ term of \eqref{eq:c1noise} dominates
(Appendix~\ref{app:diag}).

\paragraph{Which design choices carry the result.} At the same budget,
the diffusion-head fix \eqref{eq:sighead} alone, on a transition-token
encoder, reaches seen diffusion $0.063$ but leaves held-out drift at $0.697$
(worse than FIM-SDE); replacing that encoder with the moment field brings it
to $0.644$. The head fix delivers diffusion, the moment-field encoder
held-out drift; neither alone produces Table~\ref{tab:main}. The number of
experts is the largest knob ($0.740\to0.633$ held-out drift from $K{=}4$ to
$K{=}32$; Appendix~\ref{app:ablate}). No arm removed the decoder's locality
bias alone (\S\ref{sec:limits}), so we do not attribute the result to it
specifically.

\paragraph{A first test on measured data.} On the four measured series
used by FIM-SDE \citep{wang2022bisde}, under their five-fold path-MMD
protocol (Table~\ref{tab:real}, Appendix~\ref{app:diag}), our model has
lower MMD than FIM-SDE on all four, though a constant-$\sigma$ Brownian baseline is best on Facebook. But on the two fluctuation series our
predicted $\sigma$ collapses to $3$--$4\%$ of the empirical scale on every
fold (FIM-SDE: $6$--$9\%$)---a real failure mode under distribution shift,
not validation on measured data.

\section{Higher Dimension: Testing P4 and P5}
\label{sec:multid}

Two consequences of \S\ref{sec:theory} are only visible as $d$ grows:
diffusion should become starved even without noise (P5), and a fixed bin
budget should cost diffusion resolution (P4, Lemma~\ref{lem:refine}). We
test both at $d{=}2,3$ on the corpora of \S\ref{sec:setting}. Classical baselines run on regenerated evaluation sets (Appendix~\ref{app:corpus}); Table~\ref{tab:multid} reports the comparison.

\begin{table}[t]
  \centering
  \small
  \setlength{\tabcolsep}{3.2pt}
  \begin{tabular}{clcccc}
    \toprule
    & & \multicolumn{2}{c}{Drift} & \multicolumn{2}{c}{Diffusion} \\
    \cmidrule(lr){3-4}\cmidrule(lr){5-6}
    $d$ & Method & h.-o. & seen & h.-o. & seen \\
    \midrule
    \multirow{5}{*}{2}
      & Binned KM, best $B$ & 1.143 & 1.135 & 0.423 & 0.252 \\
      & Kernel KM & 1.723 & 1.643 & 0.301 & 0.179 \\
      & FIM-SDE$^\ast$ & \fdhoD & \fdseenD & \fshoD & \fsseenD \\
      & Ours & $\mathbf{\dhoD}$ & $\mathbf{\dseenD}$ & $\mathbf{\shoD}$ & $\mathbf{\sseenD}$ \\
      & \textcolor{gray}{Kernel KM, oracle $h$} & \textcolor{gray}{0.947} & \textcolor{gray}{0.704} & \textcolor{gray}{0.297} & \textcolor{gray}{0.316} \\
    \midrule
    \multirow{5}{*}{3}
      & Binned KM, best $B$ & 1.067 & 0.960 & 0.650 & 0.364 \\
      & Kernel KM & 1.991 & 2.044 & 0.453 & 0.288 \\
      & FIM-SDE$^\ast$ & \fdhoT & \fdseenT & $\mathbf{\fshoT}$ & $\mathbf{\fsseenT}$ \\
      & Ours & $\mathbf{\dhoT}$ & $\mathbf{\dseenT}$ & \shoT & \sseenT \\
      & \textcolor{gray}{Kernel KM, oracle $h$} & \textcolor{gray}{0.986} & \textcolor{gray}{0.718} & \textcolor{gray}{0.439} & \textcolor{gray}{0.355} \\
    \bottomrule
  \end{tabular}
  \caption{Median relative RMSE at $d{=}2,3$, pooled over systems
  (ours: mean of three seeds; $^\ast$FIM-SDE: a single run per dimension);
  diffusion scored on the full query grid. Classical numbers use $5{,}000$
  held-out / $300$ seen systems; binned KM at its best $B$ per column. The
  oracle tunes on the central region, so its full-grid diffusion can exceed
  the rule-of-thumb value.}
  \label{tab:multid}
\end{table}

\paragraph{P5: against classical estimators, diffusion is now starved
too.} At $d{=}2,3$ no usable classical drift estimate does meaningfully
better than predicting zero (errors $0.96$--$2.04$), and the network now
wins diffusion as well, by about a factor of two ($\shoD$ vs $0.301$
held-out at $d{=}2$, $\shoT$ vs $0.453$ at $d{=}3$). This is the clean-data
counterpart of P3: a fixed-side neighbourhood holds $\propto Nh^d$
transitions, so the local $n$ that kept clean diffusion well-determined at
$d{=}1$ is gone. Dimension, not noise, drives this: on clean records alone, kernel KM's
held-out diffusion error is still $0.196$ at $d{=}2$ and $0.334$ at $d{=}3$
($0.136$ and $0.238$ on the central region, against $\Kcs$ at $d{=}1$),
above the network's error on all records. Diffusion has joined drift in the
starved regime, and amortization pays off for both. Held-out systems are
separable across coordinates, a structure neither the network nor these
baselines exploit.

\paragraph{P4: the bin law, on classical estimators.}
Proposition~\ref{prop:binlaw} predicts that diffusion wants a finer
grid than drift and an optimal total budget growing with $d$
($B^*_g\propto N^{d/(d+4)}$). Binned KM bears this out
(Figure~\ref{fig:binlaw}, Appendix~\ref{app:figs}): drift is lowest on the coarsest grid at every
$d$, while the diffusion optimum moves from $B\approx32$--$64$ at $d{=}1$ to
the largest grid tested at $d{=}2$ and beyond it at $d{=}3$. At $d{=}3$, central-region
held-out diffusion improves from $1.20$ ($5$ bins per axis) to $0.65$
($11$), while drift worsens from $1.62$ to $1.91$.

\paragraph{Against FIM-SDE, at a fixed budget $B{=}128$.} Our drift
error is below FIM-SDE's at both dimensions ($17\%$/$8\%$ lower held-out,
$23\%$/$15\%$ lower seen). Diffusion is $19\%$ better held-out at $d{=}2$,
but at $d{=}3$ it is $5\%$/$18\%$ worse. The bin law offers a concrete
explanation: our encoder sits at $5$ bins per axis at $d{=}3$, where
classical diffusion is $1.8\times$ worse than at $11$, and by
Lemma~\ref{lem:refine} nothing downstream can recover resolution lost at
binning, a cost FIM-SDE's unbinned tokens do not pay. The $d{=}1$ ablation shows the network-side counterpart: held-out diffusion is best at $B{=}512$ ($0.127$ vs $0.136$ at $B{=}128$; Table~\ref{tab:ablate_supp}), well above the $0.001$ run-to-run variation. The decisive bin-budget
sweep remains to be run, and FIM-SDE at $d>1$ is a single run, so we treat
this reversal as observed rather than statistically resolved. On the coupled smooth family (seen validation, $2{,}422$/$1{,}524$ systems at $d{=}2$/$3$) there is no reversal: our drift error is $0.356$/$0.643$ against FIM-SDE's $0.633$/$0.962$, and diffusion $0.209$/$0.394$ against $0.313$/$0.572$; kernel KM drift is $1.19$/$1.08$.

\section{Limitations}
\label{sec:limits}

The propositions are local and Gaussian (Euler-scale steps, locally
constant fields, a conjugate shrinkage prior): they predict \emph{where}
learning should help, not the error of a trained network. Two called-for
experiments are missing (a decoder-locality-only ablation; a bin-budget
sweep at $d{=}3$): the bin law is tested on classical estimators only, and
the \emph{observed} $d{=}3$ diffusion reversal's bin-resolution explanation
remains a hypothesis. At $d{=}2,3$ only the smooth family couples coordinates and $\sigma$ is diagonal, so strongly coupled nonlinear dynamics and correlated noise are untested, and no per-coordinate classical baseline was run on the separable held-out systems; FIM-SDE at $d>1$ is a single run; the $d{=}2,3$ classical
baselines use regenerated sets with $300$ seen systems; a discontinuous
relay class stays at $0.19$--$0.21$ error; and the small measured-data test
exposes a diffusion-collapse failure mode.

\section{Conclusion}
\label{sec:conclusion}

Amortization helps where a neighbourhood's own evidence is
starved; almost always for drift, for diffusion only under observation
noise or in higher dimension. On the tested synthetic corpora the model
improves drift and noisy diffusion while kernel KM remains stronger on clean
one-dimensional diffusion; higher-dimensional results motivate tests of
resolution, coupling and distribution shift.

\bibliography{refs}

\begin{thebibliography}{35}
\providecommand{\natexlab}[1]{#1}

\bibitem[{Alon(2006)}]{alon2006systemsbiology}
Alon, U. 2006.
\newblock \emph{An Introduction to Systems Biology: Design Principles of Biological Circuits}.
\newblock Chapman \& Hall/CRC.

\bibitem[{Babu{\v{s}}ka and Melenk(1997)}]{babuska1997pum}
Babu{\v{s}}ka, I.; and Melenk, J.~M. 1997.
\newblock The Partition of Unity Method.
\newblock \emph{International Journal for Numerical Methods in Engineering}, 40(4): 727--758.

\bibitem[{Berghaus et~al.(2024)Berghaus, Cvejoski, Seifner, Ojeda, and S{\'a}nchez}]{berghaus2024fimmjp}
Berghaus, D.; Cvejoski, K.; Seifner, P.; Ojeda, C.; and S{\'a}nchez, R.~J. 2024.
\newblock Foundation Inference Models for Markov Jump Processes.
\newblock In \emph{Advances in Neural Information Processing Systems (NeurIPS)}.

\bibitem[{Boninsegna, N{\"u}ske, and Clementi(2018)}]{boninsegna2018sparse}
Boninsegna, L.; N{\"u}ske, F.; and Clementi, C. 2018.
\newblock Sparse Learning of Stochastic Dynamical Equations.
\newblock \emph{The Journal of Chemical Physics}, 148(24): 241723.

\bibitem[{B{\"o}ttcher et~al.(2006)B{\"o}ttcher, Peinke, Kleinhans, Friedrich, Lind, and Haase}]{bottcher2006noise}
B{\"o}ttcher, F.; Peinke, J.; Kleinhans, D.; Friedrich, R.; Lind, P.~G.; and Haase, M. 2006.
\newblock Reconstruction of Complex Dynamical Systems Affected by Strong Measurement Noise.
\newblock \emph{Physical Review Letters}, 97(9): 090603.

\bibitem[{Brunton, Proctor, and Kutz(2016)}]{brunton2016sindy}
Brunton, S.~L.; Proctor, J.~L.; and Kutz, J.~N. 2016.
\newblock Discovering governing equations from data by sparse identification of nonlinear dynamical systems.
\newblock \emph{Proceedings of the National Academy of Sciences}, 113(15): 3932--3937.

\bibitem[{Carion et~al.(2020)Carion, Massa, Synnaeve, Usunier, Kirillov, and Zagoruyko}]{carion2020detr}
Carion, N.; Massa, F.; Synnaeve, G.; Usunier, N.; Kirillov, A.; and Zagoruyko, S. 2020.
\newblock End-to-End Object Detection with Transformers.
\newblock In \emph{European Conference on Computer Vision (ECCV)}.

\bibitem[{Cover and Thomas(2006)}]{cover2006elements}
Cover, T.~M.; and Thomas, J.~A. 2006.
\newblock \emph{Elements of Information Theory}.
\newblock Hoboken, NJ: Wiley, 2nd edition.

\bibitem[{Cranmer, Brehmer, and Louppe(2020)}]{cranmer2020sbi}
Cranmer, K.; Brehmer, J.; and Louppe, G. 2020.
\newblock The Frontier of Simulation-Based Inference.
\newblock \emph{Proceedings of the National Academy of Sciences}, 117(48): 30055--30062.

\bibitem[{Efron and Morris(1973)}]{efron1973stein}
Efron, B.; and Morris, C. 1973.
\newblock Stein's Estimation Rule and Its Competitors---An Empirical {B}ayes Approach.
\newblock \emph{Journal of the American Statistical Association}, 68(341): 117--130.

\bibitem[{Fan and Gijbels(1996)}]{fan1996local}
Fan, J.; and Gijbels, I. 1996.
\newblock \emph{Local Polynomial Modelling and Its Applications}.
\newblock London: Chapman and Hall.

\bibitem[{Florens-Zmirou(1993)}]{florenszmirou1993}
Florens-Zmirou, D. 1993.
\newblock On Estimating the Diffusion Coefficient from Discrete Observations.
\newblock \emph{Journal of Applied Probability}, 30(4): 790--804.

\bibitem[{Friedrich et~al.(2011)Friedrich, Peinke, Sahimi, and Rahimi~Tabar}]{friedrich2011complexity}
Friedrich, R.; Peinke, J.; Sahimi, M.; and Rahimi~Tabar, M.~R. 2011.
\newblock Approaching complexity by stochastic methods: From biological systems to turbulence.
\newblock \emph{Physics Reports}, 506(5): 87--162.

\bibitem[{Goldbeter(1995)}]{goldbeter1995circadian}
Goldbeter, A. 1995.
\newblock A model for circadian oscillations in the {Drosophila} period protein ({PER}).
\newblock \emph{Proceedings of the Royal Society of London. Series B: Biological Sciences}, 261(1362): 319--324.

\bibitem[{Jacobs et~al.(1991)Jacobs, Jordan, Nowlan, and Hinton}]{jacobs1991moe}
Jacobs, R.~A.; Jordan, M.~I.; Nowlan, S.~J.; and Hinton, G.~E. 1991.
\newblock Adaptive Mixtures of Local Experts.
\newblock \emph{Neural Computation}, 3(1): 79--87.

\bibitem[{Kay(1993)}]{kay1993estimation}
Kay, S.~M. 1993.
\newblock \emph{Fundamentals of Statistical Signal Processing: Estimation Theory}.
\newblock Upper Saddle River, NJ: Prentice Hall.

\bibitem[{Lamouroux and Lehnertz(2009)}]{lamouroux2009kernel}
Lamouroux, D.; and Lehnertz, K. 2009.
\newblock Kernel-Based Regression of Drift and Diffusion Coefficients of Stochastic Processes.
\newblock \emph{Physics Letters A}, 373(39): 3507--3512.

\bibitem[{Lehle(2011)}]{lehle2011noise}
Lehle, B. 2011.
\newblock Analysis of Stochastic Time Series in the Presence of Strong Measurement Noise.
\newblock \emph{Physical Review E}, 83(2): 021113.

\bibitem[{Li et~al.(2020)Li, Wong, Chen, and Duvenaud}]{li2020latentsde}
Li, X.; Wong, T.-K.~L.; Chen, R. T.~Q.; and Duvenaud, D. 2020.
\newblock Scalable Gradients for Stochastic Differential Equations.
\newblock In \emph{International Conference on Artificial Intelligence and Statistics (AISTATS)}.

\bibitem[{Nabeel et~al.(2025)Nabeel, Karichannavar, Palathingal, Jhawar, Br{\"u}ckner, Danny~Raj, and Guttal}]{nabeel2025pydaddy}
Nabeel, A.; Karichannavar, A.; Palathingal, S.; Jhawar, J.; Br{\"u}ckner, D.~B.; Danny~Raj, M.; and Guttal, V. 2025.
\newblock Discovering stochastic dynamical equations from ecological time series data.
\newblock \emph{The American Naturalist}, 205(4): E100--E117.
\newblock Software: {PyDaddy}.

\bibitem[{Nadaraya(1964)}]{nadaraya1964}
Nadaraya, E.~A. 1964.
\newblock On Estimating Regression.
\newblock \emph{Theory of Probability and Its Applications}, 9(1): 141--142.

\bibitem[{Risken(1989)}]{risken1989fokker}
Risken, H. 1989.
\newblock \emph{The Fokker--Planck Equation: Methods of Solution and Applications}.
\newblock Springer, 2nd edition.

\bibitem[{Ruttor, Batz, and Opper(2013)}]{ruttor2013gp}
Ruttor, A.; Batz, P.; and Opper, M. 2013.
\newblock Approximate {G}aussian Process Inference for the Drift Function in Stochastic Differential Equations.
\newblock In \emph{Advances in Neural Information Processing Systems}, volume~26.

\bibitem[{Scheffer et~al.(2001)Scheffer, Carpenter, Foley, Folke, and Walker}]{scheffer2001regimeshifts}
Scheffer, M.; Carpenter, S.; Foley, J.~A.; Folke, C.; and Walker, B. 2001.
\newblock Catastrophic shifts in ecosystems.
\newblock \emph{Nature}, 413(6856): 591--596.

\bibitem[{Seifner et~al.(2025{\natexlab{a}})Seifner, Cvejoski, Berghaus, Ojeda, and S{\'a}nchez}]{seifner2025fimsde}
Seifner, P.; Cvejoski, K.; Berghaus, D.; Ojeda, C.; and S{\'a}nchez, R.~J. 2025{\natexlab{a}}.
\newblock In-Context Learning of Stochastic Differential Equations with Foundation Inference Models.
\newblock In \emph{Advances in Neural Information Processing Systems (NeurIPS)}.
\newblock ArXiv:2502.19049.

\bibitem[{Seifner et~al.(2025{\natexlab{b}})Seifner, Cvejoski, Ojeda, and S{\'a}nchez}]{seifner2025imputation}
Seifner, P.; Cvejoski, K.; Ojeda, C.; and S{\'a}nchez, R.~J. 2025{\natexlab{b}}.
\newblock Zero-shot Imputation with Foundation Inference Models for Dynamical Systems.
\newblock In \emph{International Conference on Learning Representations (ICLR)}.

\bibitem[{Shazeer et~al.(2017)Shazeer, Mirhoseini, Maziarz, Davis, Le, Hinton, and Dean}]{shazeer2017moe}
Shazeer, N.; Mirhoseini, A.; Maziarz, K.; Davis, A.; Le, Q.; Hinton, G.; and Dean, J. 2017.
\newblock Outrageously Large Neural Networks: The Sparsely-Gated Mixture-of-Experts Layer.
\newblock In \emph{International Conference on Learning Representations (ICLR)}.

\bibitem[{Siegert, Friedrich, and Peinke(1998)}]{siegert1998analysis}
Siegert, S.; Friedrich, R.; and Peinke, J. 1998.
\newblock Analysis of data sets of stochastic systems.
\newblock \emph{Physics Letters A}, 243(5--6): 275--280.

\bibitem[{Silverman(1986)}]{silverman1986density}
Silverman, B.~W. 1986.
\newblock \emph{Density Estimation for Statistics and Data Analysis}.
\newblock London: Chapman and Hall.

\bibitem[{Tsybakov(2009)}]{tsybakov2009nonparametric}
Tsybakov, A.~B. 2009.
\newblock \emph{Introduction to Nonparametric Estimation}.
\newblock New York: Springer.

\bibitem[{Vaswani et~al.(2017)Vaswani, Shazeer, Parmar, Uszkoreit, Jones, Gomez, Kaiser, and Polosukhin}]{vaswani2017attention}
Vaswani, A.; Shazeer, N.; Parmar, N.; Uszkoreit, J.; Jones, L.; Gomez, A.~N.; Kaiser, {\L}.; and Polosukhin, I. 2017.
\newblock Attention Is All You Need.
\newblock In \emph{Advances in Neural Information Processing Systems (NeurIPS)}.

\bibitem[{Wang et~al.(2011)Wang, Zhang, Xu, and Wang}]{wang2011waddington}
Wang, J.; Zhang, K.; Xu, L.; and Wang, E. 2011.
\newblock Quantifying the {Waddington} landscape and biological paths for development and differentiation.
\newblock \emph{Proceedings of the National Academy of Sciences}, 108(20): 8257--8262.

\bibitem[{Wang et~al.(2022)Wang, Fang, Jin, Ma, He, Dai, Yue, Cheng, Zhang, Pu, Wu, Yuan, Gon{\c{c}}alves, Kurths, and Ding}]{wang2022bisde}
Wang, Y.; Fang, H.; Jin, J.; Ma, G.; He, X.; Dai, X.; Yue, Z.; Cheng, C.; Zhang, H.-T.; Pu, D.; Wu, D.; Yuan, Y.; Gon{\c{c}}alves, J.; Kurths, J.; and Ding, H. 2022.
\newblock Data-Driven Discovery of Stochastic Differential Equations.
\newblock \emph{Engineering}, 17: 244--252.

\bibitem[{Watson(1964)}]{watson1964}
Watson, G.~S. 1964.
\newblock Smooth Regression Analysis.
\newblock \emph{Sankhy\={a}: The Indian Journal of Statistics, Series A}, 26(4): 359--372.

\bibitem[{Zhang, Mykland, and A{\"\i}t-Sahalia(2005)}]{zhang2005twoscales}
Zhang, L.; Mykland, P.~A.; and A{\"\i}t-Sahalia, Y. 2005.
\newblock A Tale of Two Time Scales: Determining Integrated Volatility with Noisy High-Frequency Data.
\newblock \emph{Journal of the American Statistical Association}, 100(472): 1394--1411.

\end{thebibliography}

\clearpage
\appendix

\section{Notation and Predictions at a Glance}
\label{app:notation}

Table~\ref{tab:notation} collects the symbols used throughout the
paper, and Table~\ref{tab:predictions} the five predictions of \S3.

\begin{table}[h]
  \centering
  \small
  \begin{tabular}{@{}l p{0.74\columnwidth}@{}}
    \toprule
    Symbol & Meaning \\
    \midrule
    $x_t$, $d$ & state at time $t$; state dimension \\
    $f$, $\sigma$ & drift and diffusion of \eqref{eq:sde} \\
    $\Delta x$, $\Delta t$ & increment of the state over one observed step; step length \\
    $P$, $T$, $N$ & paths per record; observations per path; transitions per record \\
    $n$ & transitions inside one neighbourhood (a bin or kernel window) \\
    $B$, $h$ & number of bins; bin side or kernel bandwidth \\
    $m_1,m_2,c_1$ & pooled first moment, second moment, lag-1 moment \eqref{eq:binstats} \\
    $\eta$ & standard deviation of additive measurement noise \\
    $\rho$ & drift signal-to-noise ratio per step, $f^2\Delta t/\sigma^2$ \\
    $\kappa$ & noise ratio, $\eta^2/(\sigma^2\Delta t)$ \\
    $K$, $\mu_k$, $h_k$ & number of local experts; anchor and width of expert $k$ \\
    \bottomrule
  \end{tabular}
  \caption{Notation used throughout.}
  \label{tab:notation}
\end{table}

\begin{table}[h]
  \centering
  \small
  \setlength{\tabcolsep}{4pt}
  \begin{tabular}{@{}>{\raggedright\arraybackslash}p{0.27\columnwidth}
                  >{\raggedright\arraybackslash}p{0.27\columnwidth}
                  >{\raggedright\arraybackslash}p{0.36\columnwidth}@{}}
    \toprule
    Regime & Local evidence & Prediction \\
    \midrule
    Drift, any $d$ & starved ($\rho\approx\rhomed$) & network beats classical by a wide margin (P1) \\
    Drift, unseen class & starved, and prior is wrong & widest seen/held-out gap (P2) \\
    Diffusion, clean, $d{=}1$ & sufficient ($1/2n$ small) & classical is hard to beat (P3) \\
    Diffusion, noisy & starved ($\kappa\gtrsim\sqrt n$) & network beats classical (P3) \\
    Bin resolution & bias vs.\ variance & $B^*_\sigma>B^*_f$; diffusion's $B^*$ grows with $d$ (P4) \\
    Diffusion, $d\ge2$ & starved ($n\propto Nh^d$) & network beats classical, even on clean data (P5) \\
    \bottomrule
  \end{tabular}
  \caption{The predictions of \S\ref{sec:theory} at a glance. Each is
  tested against measured errors in \S\ref{sec:results}--\S\ref{sec:multid}.}
  \label{tab:predictions}
\end{table}

\section{Corpus and Data Generation}
\label{app:corpus}

\paragraph{Mechanism classes.} The smooth family draws a polynomial drift of
degree $\le3$ and sets $\sigma=\sqrt{\max(0,p(x))}$ for a random polynomial
$p$ of degree $\le2$. The heterogeneous family spans ten classes chosen for
qualitative variation across state space: \texttt{periodic} (sinusoidal
drift), \texttt{triple\_well} and \texttt{quad\_well} (gradients of
multi-well potentials), \texttt{hill\_mm} (Michaelis--Menten and Hill
kinetics), \texttt{high\_degree} (polynomials of high degree),
\texttt{saturating} (drifts that flatten at large $|x|$),
\texttt{exp\_restoring} (exponentially strong restoring force),
\texttt{relay} (a switching, discontinuous drift), \texttt{damped\_osc}
(damped oscillatory drift) and \texttt{gaussian\_bump} (a localized bump on a
restoring background). Three classes (\texttt{triple\_well},
\texttt{hill\_mm}, \texttt{periodic}) are withheld from all training and used
only for held-out evaluation; the remaining seven form the seen classes.

\paragraph{Simulation and sampling.} Paths are integrated by Euler--Maruyama
on a fine internal step and then sampled at one of six regimes, given as
(observation spacing $\Delta t$, paths $P$, observations per path $T$):
$(0.008,100,64)$, $(0.004,100,128)$, $(0.004,50,256)$, $(0.002,25,512)$,
$(0.001,30,512)$ and $(0.001,12,1024)$. A record therefore holds between
$6{,}300$ and $15{,}330$ transitions before thinning (median after thinning
$\Nmed$). Systems whose paths diverge are rejected and resampled.

\paragraph{Corruptions.} Each system independently receives, with
probability $1/3$ each: additive Gaussian measurement noise whose standard
deviation is drawn uniformly from $[0,0.1]$ times half the observed range of
the paths; and Bernoulli thinning, which keeps each observation (except the
first) with a probability drawn uniformly from $[0.9,1]$. About one ninth of
systems receive both. The generator records the realized noise level and
keep probability of every system without consuming random draws, which is
what allows the validation set to be regenerated with its labels
(\S\ref{sec:setting}). The $\kappa$ statistics quoted in \S\ref{sec:theory}
use this realized noise level, each system's median $\sigma^2$ over its
query grid and its median $\Delta t$, over the $799$ noisy systems in $12$
validation shards.

\paragraph{Why two corpora per dimension at $d>1$.} At $d{=}1$ we generate
one mixed corpus from the full ten-class palette and filter by class label
at training and evaluation time. That relies on a system having exactly one
class label, which holds at $d{=}1$ but not at $d>1$: each coordinate of a
$d$-dimensional heterogeneous system draws its mechanism independently, so a
$2$D system might combine a \texttt{periodic} first coordinate with a
\texttt{triple\_well} second coordinate, and be part-seen, part-held-out. We
therefore restrict the \emph{generation palette itself}. The training corpus
draws every axis of every system from the seven seen classes, so no training
system can realize a held-out mechanism on any axis, and the held-out
evaluation corpus draws every axis from the three withheld classes. The
$d{=}2,3$ training corpora also contain their own smooth/heterogeneous
validation split ($30\%/70\%$, as at $d{=}1$), used for the seen columns.
Table~\ref{tab:corpora} gives the sizes.

\begin{table}[h]
  \centering
  \small
  \begin{tabular}{lccc}
    \toprule
    & train & seen validation & held-out eval. \\
    \midrule
    $d{=}1$ & $400{,}000$ & \multicolumn{2}{c}{$10{,}000$ (one mixed set)} \\
    $d{=}2$ & $250{,}000$ & $8{,}000$ & $5{,}000$ \\
    $d{=}3$ & $200{,}000$ & $5{,}000$ & $5{,}000$ \\
    \bottomrule
  \end{tabular}
  \caption{Corpus sizes by state dimension. At $d{=}1$, held-out and seen
  systems are filtered by class label from one validation set; at $d{=}2,3$
  they come from separately generated, palette-restricted corpora.}
  \label{tab:corpora}
\end{table}

\paragraph{Regenerated evaluation sets and noise labels.} The original
validation shards did not store noise labels, and the cluster that holds the
$d{=}2,3$ evaluation shards was unavailable for this work. Because the
generator is seeded per system, we regenerated all evaluation sets locally.
At $d{=}1$, $9{,}877$ of $10{,}000$ systems reproduce bit-identically. The
$123$ that do not are almost all \texttt{hill\_mm} ($117$ of $687$ systems
of that class); we attribute this to numerical differences in that class's
simulation across machines. These $123$ systems take the label of the
data-only noise test, which agrees with the generator's label on $95\%$ of
systems where both are available. Restricting the analysis to the
bit-identical systems instead would remove $17\%$ of \texttt{hill\_mm} and
bias the held-out averages, so we keep all systems.

\section{Proofs}
\label{app:proofs}

\paragraph{Proposition~\ref{prop:info}.} Under \eqref{eq:local} the
increments are i.i.d.\ $\mathcal N(f\Delta t,\sigma^2\Delta t)$.

\emph{Drift.} The log-likelihood of one increment is
$-(\Delta x-f\Delta t)^2/(2\sigma^2\Delta t)$ up to constants, so the Fisher
information about $f$ per increment is $\Delta t^2/(\sigma^2\Delta t)
=\Delta t/\sigma^2$, and for $n$ increments it is $n\Delta t/\sigma^2$. By
the Cram\'er--Rao bound, every unbiased $\hat f$ has
$\mathrm{Var}(\hat f)\ge\sigma^2/(n\Delta t)$. Dividing by $f^2$,
\[
  \frac{\mathrm{Var}(\hat f)}{f^2}\;\ge\;\frac{\sigma^2}{n\,\Delta t\,f^2}
  =\frac{1}{\rho\,n}.
\]
The pooled moment $m_1=\sum\Delta x_i/(n\Delta t)$ is unbiased with
variance exactly $\sigma^2/(n\Delta t)$, so it attains the bound.

\emph{Diffusion.} Write $v=\sigma^2$. With the mean known, each increment
has variance $v\Delta t$, and the Fisher information about $v$ per increment
is $1/(2v^2)$. Hence every unbiased $\hat v$ satisfies
$\mathrm{Var}(\hat v)\ge2v^2/n$, a relative variance of $2/n$. For
$m_2=\sum\Delta x_i^2/(n\Delta t)$, using $\mathbb E\Delta x^2
=\sigma^2\Delta t+f^2\Delta t^2$ and the Gaussian fourth moment,
\[
  \mathbb E\,m_2=\sigma^2+f^2\Delta t,\qquad
  \mathrm{Var}(m_2)=\frac{2\sigma^4}{n}\,(1+2\rho),
\]
so $m_2$ has relative variance $2/n$ up to a relative correction of order
$\rho$, and a bias of relative size $\rho$. By the delta method,
$\mathrm{Var}(\sqrt{m_2})\approx\mathrm{Var}(m_2)/(4\sigma^2)$, i.e.\ a
relative variance of $1/(2n)$ for $\hat\sigma$.

\emph{Ratio.} $(1/(\rho n))/(1/(2n))=2/\rho$. \qed

\paragraph{Proposition~\ref{prop:shrink}.} Write
$\tilde\theta-\theta=w(\hat\theta-\theta)+(1-w)(m-\theta)$. The local
error $\hat\theta-\theta$ has mean zero and is independent of $m-\theta$, so
the cross term vanishes and
\[
  \mathbb E(\tilde\theta-\theta)^2 = w^2v+(1-w)^2\,\mathbb E(m-\theta)^2 .
\]
(a) Under the prior, $\mathbb E(m-\theta)^2=\tau^2$. Minimizing
$w^2v+(1-w)^2\tau^2$ over $w$ gives $w^*=\tau^2/(v+\tau^2)$ and risk
$v\tau^2/(v+\tau^2)=v/(1+v/\tau^2)$. (b) For a fixed offset
$\theta=m+b$, $(m-\theta)^2=b^2$; substituting at $w=w^*$ gives
$w^{*2}v+(1-w^*)^2b^2$. Writing $r=v/\tau^2$ and $\beta=b^2/\tau^2$, the
risk relative to $v$ is $(1+r\beta)/(1+r)^2$, which is the quantity plotted
in Figure~\ref{fig:shrink}; it exceeds $1$ when $\beta>2+r$. \qed

\paragraph{Proposition~\ref{prop:lag}: means.} The observed increment is
$\Delta y_t=\Delta x_t+\varepsilon_{t+1}-\varepsilon_t$. Since the noise is
independent of the state,
\[
  \mathbb E\,\Delta y_t^2=\mathbb E\,\Delta x_t^2+2\eta^2
  =\sigma^2\Delta t+f^2\Delta t^2+2\eta^2 ,
\]
and dividing by $\Delta t$ gives \eqref{eq:m2noise}. For consecutive
increments, the noise parts share $\varepsilon_{t+1}$ with opposite signs,
so $\mathbb E[(\varepsilon_{t+1}-\varepsilon_t)(\varepsilon_{t+2}
-\varepsilon_{t+1})]=-\eta^2$. For the signal part,
$\Delta x_{t+1}=f(x_{t+1})\Delta t+\sigma\sqrt{\Delta t}\,\xi_{t+1}$ with
$f(x_{t+1})=f+f'\Delta x_t+O(\Delta x_t^2)$, and $\xi_{t+1}$ is independent
of $\Delta x_t$, so
\[
  \begin{aligned}
  \mathbb E[\Delta x_t\Delta x_{t+1}]
  &=f\Delta t\,\mathbb E\Delta x_t+f'\Delta t\,\mathbb E\Delta x_t^2+O(\Delta t^3)\\
  &=(f^2+f'\sigma^2)\Delta t^2+O(\Delta t^3).
  \end{aligned}
\]
Dividing by $\Delta t$ gives \eqref{eq:c1noise}. Adding twice
\eqref{eq:c1noise} to \eqref{eq:m2noise} cancels the $\eta^2$ terms.

\paragraph{Proposition~\ref{prop:lag}: variance.} Take $f=0$ and write
$\Delta y_t=a_t+b_t$ with $a_t=s\,\xi_t$, $s^2=\sigma^2\Delta t$, and
$b_t=e_{t+1}-e_t$, where $e_t=\varepsilon_t$ for brevity. Let
$Z_t=\Delta y_t^2+2\Delta y_t\Delta y_{t+1}$, so that
$m_2+2c_1=\sum_tZ_t/(n\Delta t)$. Split
\[
  \textstyle\sum_tZ_t = A + N_e + C
\]
into the parts quadratic in $a$, quadratic in $b$, and bilinear in $(a,b)$.
$C$ is odd in $a$, so it is uncorrelated with $A$ and $N_e$; $A$ and $N_e$
are independent. Hence $\mathrm{Var}\sum_tZ_t=\mathrm{Var}A+\mathrm{Var}N_e
+\mathrm{Var}C$, and we compute each term.

(i) $A=s^2\sum_t(\xi_t^2+2\xi_t\xi_{t+1})$. Each summand has variance
$2+4=6$, and every covariance between distinct summands involves an odd
moment of some $\xi$, so $\mathrm{Var}A=6ns^4$.

(ii) $N_e=\sum_t\big[(e_{t+1}-e_t)^2+2(e_{t+1}-e_t)(e_{t+2}-e_{t+1})\big]$.
Expanding, the terms $e_{t+1}^2-e_t^2$ telescope to boundary terms of order
one, leaving
\[
  N_e=2\textstyle\sum_t e_{t+2}\,(e_{t+1}-e_t)+O(1).
\]
Each summand $e_{t+2}(e_{t+1}-e_t)$ has variance $\eta^2\cdot2\eta^2$, and
distinct summands are uncorrelated because the highest-index $e$ in any
product of two of them appears only once. So
$\mathrm{Var}N_e=4\cdot n\cdot2\eta^4=8n\eta^4$.

(iii) Collecting the coefficient of each $a_t$: it appears in
$\Delta y_t^2$ (with $b_t$), in $2\Delta y_t\Delta y_{t+1}$ (with
$b_{t+1}$) and in $2\Delta y_{t-1}\Delta y_t$ (with $b_{t-1}$). Hence
\[
  C=2\textstyle\sum_t a_t\,(b_{t-1}+b_t+b_{t+1})
   =2\textstyle\sum_t a_t\,(e_{t+2}-e_{t-1}).
\]
The $a_t$ are independent with mean zero, so distinct summands are
uncorrelated and $\mathrm{Var}C=n\cdot4s^2\cdot2\eta^2=8ns^2\eta^2$.

Adding the three parts and dividing by $(n\Delta t)^2\sigma^4=n^2s^4$,
\[
  \begin{aligned}
  \frac{\mathrm{Var}(m_2+2c_1)}{\sigma^4}
  &=\frac{6ns^4+8n\eta^4+8ns^2\eta^2}{n^2s^4}\\
  &=\frac{6+8\kappa+8\kappa^2}{n},
  \end{aligned}
\]
since $\kappa=\eta^2/s^2$. A Monte Carlo check ($n{=}400$,
$2{\times}10^5$ replicates) returns $6.04$, $8.10$ and $8.01$ for the three
coefficients. For $\hat\sigma=\sqrt{m_2+2c_1}$ the delta method divides the
relative variance by $4$, which gives the curve in Figure~\ref{fig:bins}d.
\qed

\paragraph{Proposition~\ref{prop:binlaw}.} In a cell of side $h$, the
pooled estimate targets the occupation-weighted average of $g$ over the
cell. Expanding $g$ to second order about the cell's occupation mean $\bar
x$, the linear term averages to zero exactly, leaving a bias of
$\tfrac12\mathrm{tr}\big(\nabla^2g\,\mathrm{Cov}(x\mid\text{cell})\big)
=O(h^2)$. Linear interpolation between the registered points adds, for
twice-differentiable $g$, a reconstruction error that is also $O(h^2)$ in
value (a constant-in-bin reconstruction would instead add an $O(h)$ gradient
term, which is why the estimate must be interpolated, not held constant).
The squared relative bias is therefore $c_gh^4\propto c_gB^{-4/d}$,
with $c_g$ proportional to the squared curvature of $g$ relative to its
magnitude. Each cell holds $n=N/B$ transitions, so by
Proposition~\ref{prop:info} the relative variance is $V_gB/N$ with
$V_f=1/\rho$ and $V_\sigma=1/2$. Setting the derivative of
$R_g(B)=c_gB^{-4/d}+V_gB/N$ to zero gives
$(4/d)\,c_gB^{-4/d-1}=V_g/N$, i.e.\
$B_g^*=(4c_gN/(dV_g))^{d/(d+4)}$. At the optimum the variance term equals
$(4/d)$ times the bias term, so
\[
  R_g^*=\frac{d+4}{d}\,c_g^{d/(d+4)}\Big(\frac{dV_g}{4N}\Big)^{4/(d+4)}
  \;\propto\;N^{-4/(d+4)} .
\]
The ratio $B^*_\sigma/B^*_f=((c_\sigma/c_f)(V_f/V_\sigma))^{d/(d+4)}$
follows from $V_f/V_\sigma=2/\rho$. \qed

\paragraph{Lemma~\ref{lem:refine}.} Each statistic in \eqref{eq:binstats} is
a ratio of sums over the transitions whose start state falls in a cell. If
$G'$ refines $G$, every coarse cell is a disjoint union of fine cells, so
each coarse sum is the sum of the corresponding fine sums; counts and
$\sum x$ add in the same way, which recovers the coarse mean state. The
coarse tokens are therefore a deterministic function of the fine tokens, and
the data-processing inequality applies. The equal-budget grids we compare
($5$, $8$ and $11$ bins per axis at $d{=}3$) are not nested, so for them the
lemma motivates rather than proves the monotone improvement seen in
Figure~\ref{fig:binlaw}. \qed

\section{Classical Baselines: Implementation}
\label{app:baselines}

\paragraph{Transitions.} A transition is valid when both of its endpoints
were observed (not thinned) and $\Delta t>0$. The next increment
$\Delta x^{+}$ used by $c_1$ is set to zero when the following transition on
the same path is invalid or absent; this matches the encoder exactly.

\paragraph{Binned KM.} The grid is the encoder's grid: $B$ equal bins over
the observed range at $d{=}1$, and $\mathrm{round}(B^{1/d})$ bins per axis
at $d>1$. Each occupied bin gives $m_1$ and $\sqrt{\max(m_2,0)}$ at its mean
state; query points are linearly interpolated between bin means at $d{=}1$
and inverse-distance weighted over the $2^d$ nearest occupied bins at
$d>1$. We sweep $B\in\{16,32,64,128,256,512\}$ at $d{=}1$ and
$B\in\{8,27,64,128,216,512,1331\}$ at $d{=}2,3$.

\paragraph{Kernel KM.} The sums in \eqref{eq:binstats} are weighted by a
Gaussian kernel $\exp(-\lVert(x_i-x)/h\rVert^2/2)$ centred at the query
point $x$. The rule-of-thumb bandwidth is $h=1.06\,\hat s\,N^{-1/(4+d)}$
per axis, where $\hat s$ is the standard deviation of the observed states along that axis. The oracle evaluates $12$ bandwidths on a logarithmic grid around
the rule-of-thumb value and keeps, for each system, the one with the lowest
true error, separately for drift (scored on the full grid) and for diffusion
(scored on the central region).

\paragraph{Noise-aware kernel KM.} The noise test computes the lag-1 ratio
$r=-\sum\Delta x\,\Delta x^{+}/\sum\Delta x^2$ over the whole record; for
pure measurement noise $r\to1/2$, and for clean data $r\approx0$. When
$r\ge0.1$, diffusion uses $\max(m_2+2c_1,0)$ in place of $m_2$, and drift
uses the instrumental-variable ratio $\sum K_h\,\Delta x^{+}/\sum K_h\,\Delta t$
with the kernel centred at the \emph{current} observed state. This works
because the next increment does not contain the current observation's noise
draw, so the noise in the regressor and in the response are independent.
When $r<0.1$, the estimator is ordinary kernel KM. The test agrees with the
generator's noise label on $95\%$ of $d{=}1$ validation systems; the noisy
systems it misses have very small noise.

\paragraph{Cost.} All classical baselines together run in about one second
per validation shard on a laptop CPU at $d{=}1$.

\section{Supplementary Figures}
\label{app:figs}

\begin{figure*}[t]
  \centering
  \includegraphics{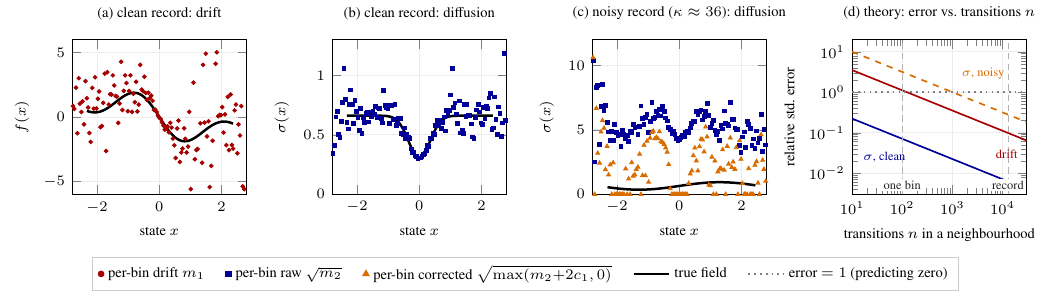}
  \caption{What one bin knows. Panels (a)--(c) show the statistics our
  encoder receives at $B{=}128$ for two real validation systems of the same
  seen class (\texttt{damped\_osc}, $N{=}12{,}800$ transitions, median $33$
  per occupied bin). \textbf{(a)} On a clean record, per-bin drift
  estimates scatter far outside the true drift (relative error $2.7$; some
  points lie off the plotted range). \textbf{(b)} Per-bin diffusion
  estimates on the same record track the true $\sigma$ (relative error
  $0.21$). \textbf{(c)} On a noisy record of the same class ($\kappa\approx36$) the
  raw estimate $\sqrt{m_2}$ (blue) is inflated by roughly an order of
  magnitude, and the textbook correction $m_2+2c_1$
  (Proposition~\ref{prop:lag}; orange) is too noisy to help: it is negative
  in $30\%$ of bins (plotted at $0$) and still has relative error $4.2$. \textbf{(d)} The bounds of
  Propositions~\ref{prop:info} and~\ref{prop:lag} as a function of the number
  of transitions $n$, at the corpus medians ($\rho{=}\rhomed$ for drift,
  $\kappa{=}\kapmed$ for noisy diffusion). Vertical lines mark one bin at
  $B{=}128$ ($n\approx100$) and a whole record ($n\approx\Nmed$). For a
  single bin, drift and noisy diffusion lie above the dotted line, i.e.\ are
  no better than predicting zero, while clean diffusion is far below it.}
  \label{fig:bins}
\end{figure*}

\begin{figure}[h]
  \centering
  \includegraphics{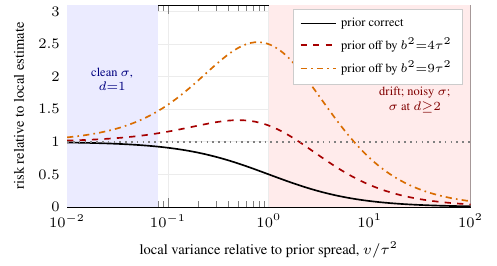}
  \caption{Shrinkage toward a learned prior (Proposition~\ref{prop:shrink}),
  as risk relative to the local estimate alone (dotted line at $1$). With a
  correct prior (solid) the gain grows with $v/\tau^2$. With a prior that is
  wrong by a fixed offset $b$ (dashed, dash-dotted), combining can be
  \emph{worse} than the local estimate at intermediate $v/\tau^2$. Shaded
  bands mark, schematically, where the regimes of this paper sit: clean
  diffusion at $d{=}1$ has small $v$ (blue), while drift, noisy diffusion and
  diffusion at $d\ge2$ have large $v$ (red).}
  \label{fig:shrink}
\end{figure}

\begin{figure}[h]
  \centering
  \includegraphics{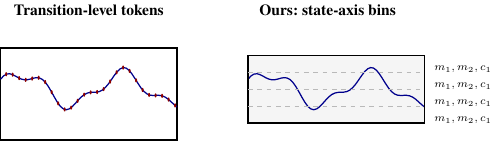}
  \caption{Two ways to turn observed paths into attention tokens.
  \emph{Left}: one token per observed transition, giving $P(T{-}1)$ tokens
  (up to $15{,}300$ in our corpus). \emph{Right}: the
  moment-field encoder bins the \emph{state} $x$ (horizontal bands), not time,
  and pools the statistics \eqref{eq:binstats} from all $P$ paths into at
  most $B$ bin tokens ($128$ in this paper).}
  \label{fig:momentbins}
\end{figure}

\begin{figure}[h]
  \centering
  \includegraphics{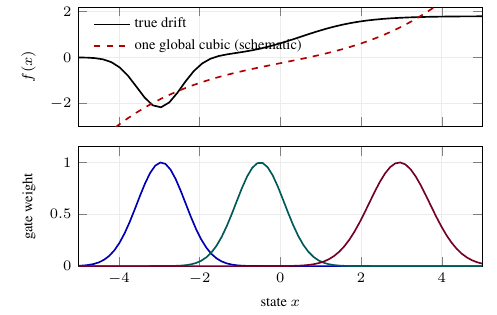}
  \caption{Why the output is local (schematic, $d{=}1$). \emph{Top}: a drift
  with a well on the left, a rising slope in the middle and a flat saturated
  tail on the right (solid), against an illustrative compromise of one global
  cubic (dashed): steepening the middle to help the well, or flattening the
  tail, always costs accuracy somewhere that did not need it.
  \emph{Bottom}: gate weights of three local experts (illustrative count;
  $K{=}32$ in the paper), each responsible for one region and blending
  smoothly into its neighbours through \eqref{eq:recombine}.}
  \label{fig:whyalocal}
\end{figure}

\begin{figure}[h]
  \centering
  \includegraphics{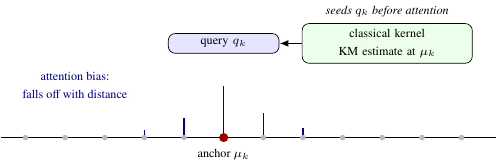}
  \caption{Locality-biased decoding for one local expert (schematic). Grey
  dots are encoder bin tokens along the state axis; blue bars are the
  additive attention bias, peaked at the expert's anchor $\mu_k$ (red) and
  falling off with distance. Before any attention runs, the query is seeded
  with the classical estimate at $\mu_k$ (green), so training only has to
  learn a correction to it. The shared query $q_0$ receives neither the bias
  nor the seed.}
  \label{fig:localdecode}
\end{figure}

\begin{figure}[h]
  \centering
  \includegraphics{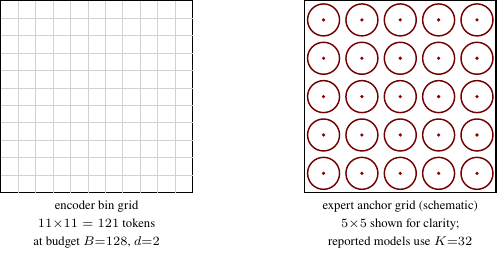}
  \caption{The two $d$-dimensional grids of the model at $d{=}2$, drawn side
  by side so they are not conflated. \emph{Left}: the encoder's bin grid,
  fine and restricted to visited cells. \emph{Right}: the decoder's anchor
  grid, coarser by construction because each anchor carries a full local
  polynomial rather than a single statistic. At $K{=}32$, anchors fill $32$
  of $6^2$ cells at $d{=}2$ and $32$ of $4^3$ at $d{=}3$.}
  \label{fig:gridexpert}
\end{figure}

\begin{figure}[h]
  \centering
  \includegraphics{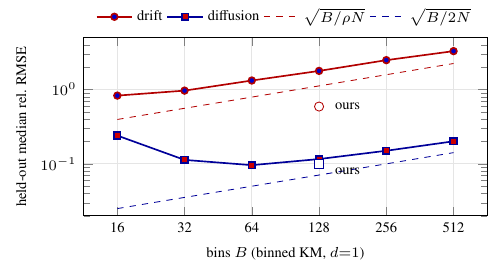}
  \caption{Binned KM error against bin count at $d{=}1$ (filled markers),
  with the variance-only prediction of Proposition~\ref{prop:binlaw}
  (dashed; corpus-median $\rho{=}\rhomed$, $N{=}\Nmed$, no fitted
  constants). Drift follows the predicted $\sqrt B$ slope and is above $1$
  from $B{=}64$ on. Diffusion has an interior optimum. Hollow markers: our
  network, whose input is the $B{=}128$ statistics.}
  \label{fig:binsweep}
\end{figure}

\begin{figure}[h]
  \centering
  \includegraphics{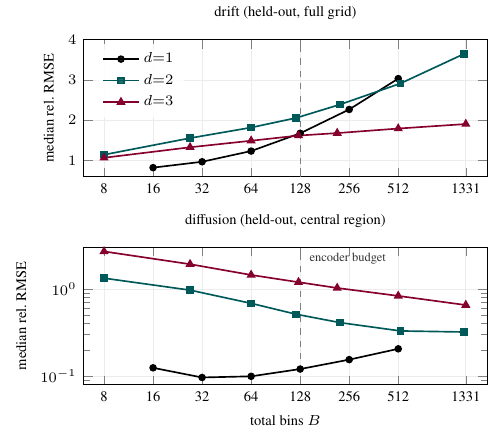}
  \caption{The bin law on classical binned KM (held-out systems) vs
  total grid cells; medians pooled over systems (so $d{=}1$ differs slightly
  from Figure~\ref{fig:binsweep}). \emph{Top}: drift error is lowest on the
  coarsest grid at every $d$. \emph{Bottom}: diffusion's optimum moves to
  finer grids as $d$ grows. The dashed line is our encoder's budget
  $B{=}128$: $5$ bins per axis at $d{=}3$, where classical diffusion is
  still falling steeply.}
  \label{fig:binlaw}
\end{figure}

Figures~\ref{fig:bins}--\ref{fig:binlaw} support the main text: what one bin knows (Figure~\ref{fig:bins}), shrinkage toward a prior (Figure~\ref{fig:shrink}), the two tokenizations (Figure~\ref{fig:momentbins}), the local output and decoder (Figures~\ref{fig:whyalocal}--\ref{fig:gridexpert}), and the bin sweeps (Figures~\ref{fig:binsweep} and~\ref{fig:binlaw}).

\section{Additional $d{=}1$ Diagnostics}
\label{app:diag}

\begin{table}[h]
  \centering
  \small
  \begin{tabular}{lccc}
    \toprule
    Series & Brownian & FIM-SDE & Ours \\
    \midrule
    Facebook (minute prices) & \textbf{0.205} & 0.312 & 0.226 \\
    Tesla (minute prices)    & 0.221 & 0.239 & \textbf{0.215} \\
    Wind-speed fluctuations  & 0.607 & 0.430 & \textbf{0.423}$^\dagger$ \\
    Oil-price fluctuations   & 0.659 & 0.495 & \textbf{0.476}$^\dagger$ \\
    \bottomrule
  \end{tabular}
  \caption{Mean path-MMD on four measured series (lower is better),
  five-fold protocol of \citet{wang2022bisde}. FIM-SDE is the same
  from-scratch checkpoint as in Table~\ref{tab:main}; Brownian is a
  constant-$\sigma$ baseline. $^\dagger$On every fold of these two series our
  predicted $\sigma$ collapses below $5\%$ of the empirical scale.}
  \label{tab:real}
\end{table}

\paragraph{The $c_1$ signal.} The identity behind
Proposition~\ref{prop:lag} holds numerically. On an Ornstein--Uhlenbeck
process ($\sigma^2{=}0.25$, $\eta{=}0.02$, $\Delta t{=}0.005$) we measure a
noise inflation of $m_2$ of $0.159$ (predicted $2\eta^2/\Delta t=0.160$),
$c_1{=}-0.078$ (predicted $-0.080$) and $m_2+2c_1{=}0.254$ (true $0.25$).
Applied unconditionally, the correction makes binned KM diffusion worse at
every $B$ (e.g.\ $0.096\to0.175$ at $B{=}64$), the threefold variance
penalty of Proposition~\ref{prop:lag} on clean systems. Which signal in
$c_1$ does the trained network read? We compare it with a control trained on
randomly shuffled increment pairs, which keeps all capacity and inputs but
destroys the information in $c_1$. If the network used $c_1$ only to cancel
noise, the control should fall behind most at \emph{fine} sampling, where
$2\eta^2/\Delta t$ is largest. It does the opposite: the penalty from losing
$c_1$ grows from $0.015$ at native sampling to $0.124$ at $16\times$ coarser
sampling, where the mean-reversion term $f'\sigma^2\Delta t$ of
\eqref{eq:c1noise} dominates. The network reads $c_1$ mainly as a
mean-reversion signal. A practical corollary: accuracy degrades gracefully
down to $2\times$ coarser sampling than in training (seen diffusion
$0.078\to0.090$) and collapses by $8\times$ ($0.218$).

\section{Ablation Sweeps at $d{=}1$}
\label{app:ablate}

All arms in this appendix are trained at a reduced $15$K-step budget off a
\emph{reference} configuration ($K{=}8$ experts, $B{=}64$ bins, encoder depth
$4$), changing one knob at a time. They are comparable with each other but
not with Table~\ref{tab:main}. Table~\ref{tab:ablate_main} varies the number
of experts and shows the stacked final configuration;
Table~\ref{tab:ablate_supp} varies bin count, encoder depth and corpus size.

\begin{table}[h]
  \centering
  \small
  \setlength{\tabcolsep}{3pt}
  \begin{tabular}{llcccc}
    \toprule
    & setting & \multicolumn{2}{c}{drift} & \multicolumn{2}{c}{$\sigma$} \\
    \cmidrule(lr){3-4}\cmidrule(lr){5-6}
    & & h.-o. & seen & h.-o. & seen \\
    \midrule
    \multirow{5}{*}{$K$}
      & 4  & 0.740 & 0.311 & 0.194 & 0.125 \\
      & 8  & 0.678 & 0.281 & 0.133 & 0.079 \\
      & 16 & 0.657 & 0.273 & 0.128 & 0.079 \\
      & 32 & 0.633 & \textbf{0.266} & \textbf{0.125} & \textbf{0.074} \\
      & 64 & \textbf{0.623} & 0.267 & 0.126 & 0.078 \\
    \midrule
    \multirow{2}{*}{stacked}
      & $K16,B128$,\,d2 & 0.653 & 0.273 & 0.130 & 0.073 \\
      & $K32,B128$,\,d1 & \textbf{0.624} & \textbf{0.267} & \textbf{0.121} & \textbf{0.072} \\
    \bottomrule
  \end{tabular}
  \caption{Number of local experts $K$, and the stacked configurations
  (d$=$encoder depth). The number of experts has the largest effect of any
  knob; returns diminish beyond $K{=}32$. The last row is the configuration
  used throughout the paper.}
  \label{tab:ablate_main}
\end{table}

\begin{table}[h]
  \centering
  \small
  \setlength{\tabcolsep}{3pt}
  \begin{tabular}{llcccc}
    \toprule
    & setting & \multicolumn{2}{c}{drift} & \multicolumn{2}{c}{$\sigma$} \\
    \cmidrule(lr){3-4}\cmidrule(lr){5-6}
    & & h.-o. & seen & h.-o. & seen \\
    \midrule
    \multirow{4}{*}{bins $B$}
      & 16  & 0.696 & 0.296 & 0.145 & 0.087 \\
      & 64  & 0.678 & 0.281 & 0.133 & 0.079 \\
      & 128 & \textbf{0.664} & \textbf{0.279} & 0.136 & 0.080 \\
      & 512 & 0.678 & 0.284 & \textbf{0.127} & 0.079 \\
    \midrule
    \multirow{4}{*}{enc.\ depth}
      & 1 & \textbf{0.672} & 0.284 & 0.136 & \textbf{0.077} \\
      & 2 & 0.674 & 0.283 & \textbf{0.131} & 0.081 \\
      & 4 & 0.678 & \textbf{0.281} & 0.133 & 0.079 \\
      & 8 & 0.729 & 0.301 & 0.157 & 0.090 \\
    \midrule
    \multirow{4}{*}{corpus}
      & 10\%  & 0.700 & 0.285 & 0.142 & 0.081 \\
      & 20\%  & 0.677 & 0.286 & 0.141 & \textbf{0.078} \\
      & 50\%  & \textbf{0.676} & 0.284 & 0.141 & 0.084 \\
      & 100\% & 0.678 & \textbf{0.281} & \textbf{0.133} & 0.079 \\
    \bottomrule
  \end{tabular}
  \caption{Secondary knobs. Held-out drift is best at $B{=}128$ and
  held-out diffusion at $B{=}512$, the network-side counterpart of
  $B^*_\sigma>B^*_f$ (Proposition~\ref{prop:binlaw}). Encoder depth is flat
  from $1$ to $4$ blocks and worse at $8$. Training on $20\%$ of the corpus
  performs about as well as the full corpus.}
  \label{tab:ablate_supp}
\end{table}

\paragraph{Run-to-run variability.} Two launches of an identical
configuration differed by $0.007$ in held-out drift and $0.001$ in diffusion
from nondeterminism alone (GPU atomics, data-loader order). We do not read
differences below this level as meaningful.

\section{Relationship to Mixture-of-Experts}
\label{app:moe}

We call the local components $a_k$ ``experts'' for the shape of the
architecture, a gated sum of specialized local predictors, not for a
functional resemblance to mixture-of-experts as usually practised
\citep{jacobs1991moe,shazeer2017moe}. Three differences separate the two.
First, the gate $w_k(x)$ is a fixed function of the query location $x$, not
a learned routing function of a hidden representation. Second, the anchors
$\mu_k$ sit on a fixed grid rather than being learned to specialize on
clusters in the data. Third, every expert contributes at every query point,
so there is no sparsity and no conditional computation of the kind that
makes mixture-of-experts useful for scaling model capacity. What we have is
closer to a partition-of-unity local regression, or a radial-basis-function
network with polynomial rather than constant local fits: a classical form of
localization, made trainable.

\section{Bin and Anchor Counts by Dimension}
\label{app:dcounts}

\paragraph{Encoder bins.} At $d{=}1$ the $B$ bins are equal intervals of
the observed range. At $d>1$ the encoder places bins on a product grid over
the observed range with $\mathrm{round}(B^{1/d})$ bins per axis, keeping
only visited cells. At $B{=}128$: $128$ bins at $d{=}1$; an $11\times11$
grid ($121$ cells) at $d{=}2$; a $5\times5\times5$ grid ($125$ cells, only
$5$ per axis) at $d{=}3$.

\paragraph{Decoder anchors.} At $d{=}1$ the $K$ anchors are equally spaced.
At $d>1$ they sit on a product grid of side $\lceil K^{1/d}\rceil$ with a
learned offset of up to half a cell. At $K{=}32$: $32$ of $6\times6$ cells
are filled at $d{=}2$, but only $32$ of $4\times4\times4$ at $d{=}3$, so
experts sit considerably more sparsely at $d{=}3$. The number of learned
scalars per expert also grows with $d$, since $\mu_k$ and $h_k$ are
$d$-dimensional and the polynomial basis has $\binom{d+3}{3}$ drift terms.

\end{document}